\documentclass[aps, prd, reprint, notitlepage, a4paper, floats, amsmath, amssymb, amsfonts,superscriptaddress,showpacs, showkeys,nofootinbib,longbibliography]{revtex4-2}

\pdfoutput=1
\usepackage[english]{babel}
\usepackage{caption}
\usepackage{ragged2e}

\usepackage{graphicx}
\usepackage{subcaption}
\usepackage[usenames,dvipsnames]{xcolor}
\usepackage[normalem]{ulem}
\usepackage{booktabs}
\definecolor{dodgerblue}{HTML}{1E90FF}
\definecolor{viennared}{HTML}{DA0A14}
\usepackage[
	bookmarksnumbered, bookmarksopen, bookmarksopenlevel=2,
	breaklinks=true,
	colorlinks=true, filecolor=viennared, citecolor=dodgerblue,
	linkcolor=viennared, urlcolor=dodgerblue, menucolor=viennared
    ]{hyperref}

\usepackage[english]{babel}
\allowdisplaybreaks[1]
\usepackage[utf8]{inputenc}
\usepackage{lmodern}
\usepackage{booktabs}
\usepackage{diagbox}
\usepackage{dcolumn}
\usepackage{comment}
\usepackage{physics}
	\newcolumntype{.}{D{.}{.}{13}}
	\newcolumntype{d}[1]{D{.}{.}{#1}}
\usepackage{amsfonts}
\usepackage{amssymb}
\usepackage{ragged2e}
\usepackage{tikz}
\usepackage{accents}
\usetikzlibrary{arrows.meta,decorations.pathreplacing}

\allowdisplaybreaks
\graphicspath{{fig/}}

\newcommand{\ULB}{\affiliation{Universit\'e Libre de Bruxelles, BLU-ULB Brussels Laboratory of the Universe, C.P. 231, B-1050 Bruxelles, Belgium}}
\newcommand{\UMONS}{\affiliation{Physique de l'Univers, Champs et Gravitation, 
Universit\'e de Mons -- UMONS,\\Place du Parc 20, 7000 Mons, Belgium}}
\newcommand{\AEI}{\affiliation{Max Planck Institute for Gravitational Physics (Albert Einstein Institute), D-14476 Potsdam, Germany}}
\newcommand{\soton}{\affiliation{Mathematical Sciences and STAG Research Centre, University of Southampton, Southampton, SO17 1BJ, United Kingdom}}
\newcommand{\UCD}{\affiliation{School of Mathematics \& Statistics, University College Dublin, Belfield, Dublin 4, Ireland}}

\newcommand{\beq}{\begin{equation}}
\newcommand{\eeq}{\end{equation}}
\newcommand{\bea}{\begin{eqnarray}}
\newcommand{\eea}{\end{eqnarray}}
\newcommand{\bit}{\begin{itemize}}
\newcommand{\eit}{\end{itemize}}
\newcommand{\ben}{\begin{enumerate}}
\newcommand{\een}{\end{enumerate}}

\begin{document}

\title{
Transition to plunge in eccentric mass-asymmetric binary coalescence:\\
I. Composite model from self-force theory
}

\author{Leor Barack}
\soton

\author{Geoffrey Comp\`ere}\email{geoffrey.compere@ulb.be}
\ULB

\author{Guillaume Lhost}\email{guillaume.lhost@umons.ac.be}
\UMONS
\author{Oliver Long}
\UCD
\AEI
\author{Gabriel Andres Piovano}
\UMONS
\ULB

\begin{abstract}

We propose a model of the transition to plunge in eccentric black-hole binaries with large mass ratios in the framework of self-force theory. The orbital evolution is described as a composite of two geodesic segments (homoclinic and heteroclinic) that approximate the final approach and plunge motions, which are joined smoothly through a local transition solution using matched asymptotic expansions. Our formulation here is for a nonspinning secondary in an equatorial orbit around a (nonextremal) Kerr black hole, and we work at leading order in the mass ratio. We call special attention to the dependence of the transition dynamics on the orbital anomaly phase at the end of the inspiral stage, and explore it with numerical examples in a scalar-charge toy model, where the necessary self-force input is obtainable using existing codes.  For the purely gravitational case we present examples of composite transition-plunge orbits and corresponding gravitational waveforms in a particular case where the necessary the self-force input can be obtained from asymptotic flux calculations. We discuss a program to incorporate future extensions of our model within the existing platform for fast waveform generation for gravitational-wave astronomy. 

\end{abstract}

\maketitle

\tableofcontents

\section{Introduction}

Mergers of binary black holes with a large mass asymmetry are key potential sources of gravitational waves for both ground-based and space-borne observatories
\cite{Miller:2004va,Amaro-Seoane:2018gbb}. Their evolution proceeds through a long, slow inspiral to a plunge, merger and subsequent black-hole ringdown. Depending on the component masses and the detector's frequency band, the final stages can contribute a substantial fraction of the integrated signal-to-noise ratio \cite{Smith:2013mfa}. An accurate description of the transition to plunge is essential for constructing coherent models of the inspiral--merger--ringdown  waveforms,  and for relating between properties of the late inspiral to those of the merger and remnant.

The first descriptions of the transition to plunge from quasi-circular (QC) inspiral were developed in the effective-one-body (EOB) framework by Buonanno and Damour \cite{Buonanno:2000ef} and in the small-mass-ratio expansion by Ori and Thorne \cite{Ori:2000zn}. The latter construction addressed the breakdown of adiabatic evolution near the innermost stable circular orbit (ISCO) by introducing a distinct transition regime preceding the plunge. Kesden subsequently refined this calculation 
\cite{Kesden:2011ma}. Comp\`ere, Fransen, and Jonas extended the analysis to near-extremal Kerr black holes, and identified the Painlev\'e~I structure of the leading transition equation at fixed subextremal spin \cite{Compere:2019cqe}.

The transition to plunge in the QC case has since been reformulated within a systematic self-force expansion. Comp\`ere and K\"uchler developed asymptotic matching between the QC inspiral and transition, including post-adiabatic corrections \cite{Compere:2021iwh,Compere:2021zfj}.
Subsequent work formulated a complete multiscale framework for transition
waveforms \cite{Kuchler:2024esj}, extended the phase-space approach through
the plunge and merger--ringdown for nonspinning binaries
\cite{Kuchler:2025hwx}, and generalized the transition waveform model to
include the spin of the primary \cite{Honet:2025dho}. The nonspinning,
QC merger--ringdown signal has also been dissected into
quasinormal-mode, tail and memory contributions, including nonlinear
effects \cite{Bourg:2026clj}. From a complementary mathematical
perspective, the boundary conditions inherited from the slowly evolving
inspiral have been shown to select the tritronqu\'ee solution of
Painlev\'e~I, whose universality has been interpreted in terms of
catastrophe theory \cite{RibesMetidieri:2026tat}.

In parallel, the EOB framework has assembled the transition dynamics into complete inspiral--merger--ringdown waveform models. Comparisons with black-hole
perturbation theory first established \cite{Nagar:2006xv}, and then refined \cite{Damour:2007xr} this description for
QC inspiral and plunge in Schwarzschild spacetime. Studies of equatorial Kerr trajectories
later characterized the spin dependence of the merger and quasinormal-mode
excitation, providing small-mass-ratio information for EOB models that
also cover comparable masses \cite{Barausse:2011kb,Taracchini:2014zpa}.
Hybrid approaches have likewise combined self-force information and
EOB-calibrated dissipation with a phenomenological description of merger
and ringdown \cite{Huerta:2014wka}.

Since mass-asymmetric astrophysical systems can have significant eccentricity at the end of inspiral, it remains an important task to extend this work beyond the QC case. Sundararajan proposed a generalization of the Ori--Thorne construction allowing for both eccentricity and orbital plane precession \cite{Sundararajan:2008bw}. For plane-precessing QC orbits, Apte and Hughes subsequently corrected an inconsistency in the treatment of radial and polar motion by reformulating the transition in Mino time \cite{Apte:2019txp}. Their generalized prescription provided trajectories for the companion study of merger waveforms and quasinormal-mode excitation by Lim {\it et al.}\ \cite{Lim:2019xrb}.

Early studies of eccentric equatorial Kerr inspirals established the importance of
zoom--whirl behavior near the transition to plunge
\cite{Glampedakis:2002ya}. O'Shaughnessy developed an early model of the
eccentric transition and emphasized that its duration depends sensitively
on the initial conditions \cite{OShaughnessy:2002tbu}. More recently,
Becker {\it et al.}~\cite{Becker:2024xdi,Becker:2025zzw} constructed eccentric inspiral--transition--plunge trajectories using an extended Ori--Thorne prescription. In a complementary analytical development, the late adiabatic inspiral was expanded in the small mass ratio on the approach to the separatrix \cite{Lhost:2024jmw}.  

The extension of EOB models to eccentric binaries has progressed through both analytical developments and comparisons with waveforms from  numerical relativity simulations. An EOB formulation of radiation reaction for eccentric orbits was presented in \cite{Bini:2012ji,Hinderer:2017jcs}. Noncircular waveform and flux
corrections were subsequently developed at increasing post-Newtonian
orders, with improved treatments of spin effects, hereditary
contributions and resummation
\cite{Khalil:2021txt,Placidi:2021rkh,Albanesi:2022xge,Placidi:2023ofj,Gamboa:2024imd}.
Comparisons with perturbative waveforms and fluxes for eccentric Kerr
orbits helped assess and improve the description of radiation reaction \cite{Albanesi:2021rby,Albanesi:2022ywx}, while self-force-informed EOB potentials provided a complementary route toward small-mass-ratio models \cite{Nagar:2022fep}.
These developments have supported several families of eccentric,
aligned-spin waveform models: \texttt{SEOBNRE} and its extensions
\cite{Cao:2017ndf,Liu:2019jpg,Liu:2021pkr,Liu:2023dgl}, the successive
\texttt{SEOBNRv4EHM}, \texttt{SEOBNRv5EHM}, and \texttt{SEOBNRv6EHM} models
\cite{Ramos-Buades:2021adz,Gamboa:2024hli,Gamboa:2026jht}, and the noncircular
\texttt{TEOBResumS} models
\cite{Chiaramello:2020ehz,Nagar:2021gss,Nagar:2021xnh,Nagar:2024dzj,Nagar:2024oyk}.
Comparisons with numerical relativity demonstrate high accuracy within
the tested regions of parameter space. However, many comparable-mass
implementations inherit merger--ringdown prescriptions calibrated to
QC coalescences, leaving their applicability to systems with
significant residual eccentricity less well established.

Dedicated small-mass-ratio studies have begun to address this limitation
directly. Albanesi {\em et al.}~constructed an EOB waveform model for
QC and eccentric inspirals in Schwarzschild spacetime,
including an eccentricity-dependent ringdown informed by
Regge--Wheeler--Zerilli (RWZ) waveforms \cite{Albanesi:2023bgi}. In Kerr, Faggioli {\em et al.}~characterized the merger--ringdown radiation from critical equatorial geodesic plunges asymptotic to unstable circular orbits \cite{Faggioli:2025hff}. Becker et al.\ computed waveforms from eccentric inspiral--transition--plunge trajectories based on the extended Ori--Thorne prescription, investigating the dependence of quasinormal-mode
excitation and late-time tails on eccentricity and radial phase
\cite{Becker:2025zzw}. More recently, Faggioli et al.\ used time-domain Teukolsky waveforms sourced by EOB-driven eccentric equatorial inspirals and plunges to construct a Kerr merger--ringdown model incorporating residual eccentricity and mode mixing \cite{Faggioli:2026alx}. Features of eccentricity were also more systematically studied within numerical relativity \cite{Nee:2025zdy}. 

These waveform developments strengthen the motivation for a first-principle transition-to-merger framework based on asymptotically matched expansions that extends the established QC framework \cite{Kuchler:2024esj,Kuchler:2025hwx}. In this paper, we provide such a framework at leading order in the small mass ratio expansion, including the primary spin in the description of the orbital motion. This provides a first necessary stepping stone towards the construction of an inspiral--merger--ringdown waveform model based on self-force theory without any tuning to numerical relativity.

Before presenting our analysis, we review some essential aspects of the dynamics of transition to plunge with eccentricity, as contrasted with the more familiar case of QC transition.  The description builds on existing literature, although we could not find all these results stated explicitly in any single source. The following description assumes an inspiral in the equatorial plane of a subextremal Kerr black hole that ends with a nonzero eccentricity.  

\subsection{Qualitative features of transition to plunge with eccentricity}

The dynamics of transition with eccentricity is fundamentally different from that of QC transition. It occurs around an unstable critical locus in the parameter space of geodesic orbits (the ``separatrix'') rather than at a quasi-stable saddle point of the effective radial potential (the ISCO). As a result, the transition dynamics in the eccentric case is controlled predominantly by the (destabilizing) effect of the background effective force, and not through an intricate play between background and radiation-reaction forces, as it is in the QC case. One essential consequence is a stark difference in how the transition timescale depends on the small mass-ratio $\varepsilon$: it is $\propto\log\varepsilon$ for eccentric orbits \cite{OShaughnessy:2002tbu}, compared to $\propto\varepsilon^{-1/5}$ in the QC case \cite{Ori:2000zn}. For $\varepsilon\ll 1$, therefore, the transition is much more rapid in the eccentric case. Correspondingly, the amount of specific orbital energy lost in gravitational waves during the transition is typically smaller, scaling  as $\sim\varepsilon\log\varepsilon$ compared to $\sim\varepsilon^{4/5}$ in the QC case.

Mathematically, QC transition is described by a type-I Painlev\'{e} equation of motion of the schematic form $\ddot{x}=-\alpha_\star x^2-\varepsilon\beta_\star t$ \cite{Compere:2019cqe}, where $x$ is a measure of distance from the critical separatrix, $t$ is time, an overdot is a time derivative, and $\alpha_\star$ and $\beta_\star$ are positive constants. The first and second terms on the right-hand side here arise from the background radial potential and the radiation-reaction force, respectively. The background force is $\propto x^2$ since the transition occurs at a saddle point of the effective potential. In contrast, the transition equation of motion in the eccentric case has the approximate form $\ddot{x}=x/\Gamma_\star^{2}$, with $\Gamma_\star$ a constant, giving rise to a local exponential runaway at the transition. The equation has the first integral $\dot{x}^{\,2}= v_\#^2+x^2/\Gamma_\star^2$, where $v_\#<0$ is the inward radial velocity at $x=0$, whose value is determined (as we shall see) by the accumulated radiation-reaction effect during the final orbital segment after separatrix crossing.  Radiation reaction therefore drives the ultimate transition across the potential barrier (and provides initial conditions for it) but the local transition dynamics is predominantly controlled by the background effective potential. 
Clearly, the transition dynamics in the eccentric case cannot be considered a straightforward generalization of the QC one. 

In the QC case one naturally identifies an adiabatic inspiral phase, where principal orbital elements (e.g., specific energy and angular momentum) vary only by amounts of order $\varepsilon$ per orbit, and a transition phase where this scaling breaks down. This distinction is more subtle in the eccentric case, where the evolution of energy and angular momentum remains slow throughout the transition: during the brief transition phase, lasting only $\Delta t\propto\log\varepsilon$, the specific energy and angular momentum continue to evolve essentially adiabatically, with a change per epicyclic orbit of only $O(\varepsilon\log\varepsilon)$. Nonetheless, one can still identify a distinct transition regime, characterized by a zoom-whirl behavior \cite{Glampedakis:2002ya} and an accentuated dependence of the dynamics on the orbital anomaly at transition.  In our work here we shall define consecutive episodes of inspiral and transition, but it should be kept in mind that this split does not hinge on the usual notion of adiabaticity breakdown. 

The dominance of the background potential makes the transition dynamics somewhat simpler than it is in the QC case, except in one important aspect, namely the critical dependence on the transition's anomaly phase. This striking behavior, already noted in \cite{Becker:2024xdi,Becker:2025zzw,Faggioli:2025hff,Faggioli:2026alx}, causes, for instance, the time interval between separatrix crossing and the ultimate capture by the primary object to have a {\it discontinuous} dependence on the anomaly phase at separatrix crossing. We will further analyze this behavior and demonstrate it with numerical examples.  

\subsection{Structure of this paper }

In Section~\ref{sec:dyn} we review the self-force equations of motion for eccentric equatorial orbits in Kerr spacetime, define separatrix crossing, and introduce the small mass ratio expansion. In Section~\ref{sec:epochs} we consequently define a split of the orbital evolution into stages---inspiral, final approach, transition and plunge---and construct asymptotic expansions connecting these epochs. We also identify and quantify the dependence of the transition dynamics on the radial phase at separatrix crossing (henceforth `crossing phase') and on the accumulated self-force effect. Then in Section~\ref{sec:composite} we construct a composite model of the leading-order transition trajectory, valid uniformly from the end of inspiral through to the end of plunge. 

Section~\ref{sec:scalar} employs a scalar charge toy model in Schwarzschild spacetime (where full self-force information is available) to numerically investigate the transition dynamics and its dependence on the final eccentricity and crossing phase. In Section~\ref{sec:waveforms} we return to the purely gravitational problem, focusing on the case where the separatrix crossing occurs immediately after the last periastron passage. In this case the relevant gravitational self-force input can be obtained using asymptotic flux calculations, achievable with current numerical computation technology. To this end, we develop and numerically implement a frequency-domain formulation of gravitational radiation from critical orbits in Schwarzschild spacetime, details of which will be fully described in an accompanying paper \cite{TE_Paper2}. Here we use the code to compute composite transition trajectories and their associated merger--ringdown waveforms.

Finally, in Sec.~\ref{sec:conclusion}, we summarize our results, discuss the current limitations of our model, and review the prospects for its future extension into the full parameter space of astrophysically relevant systems and to higher order in the mass ratio.

Throughout this work we use geometrized units with $G=1=c$.

\section{Near-separatrix dynamics}
\label{sec:dyn}

In this section we describe the equations of motion governing the dynamics during the transition to plunge, and consider their expansion in the small mass ratio $\varepsilon$. We also review the qualitative picture of the transition dynamics in the language of motion in a slowly evolving effective potential. 

\subsection{Equations of motion with self-force}

We consider a point particle of mass $m_p$ initially in a bound orbit around a Kerr black hole of mass $M$ and spin angular momentum $J=M a$, in the domain where the mass ratio is very small: 
\begin{align}
    \varepsilon:=m_p/M\ll 1.
\end{align}
Using a Boyer-Lindquist  coordinate system $x^\alpha=(t,r,\theta,\varphi)$ based on the primary, the orbit of the secondary body is described by $x^\alpha=x^\alpha_p(\tau)$, with tangent four velocity $u^\alpha=dx^\alpha_p/d\tau$, where $\tau$ is proper time along the orbit measured with the background Kerr metric. 
We limit our analysis to equatorial orbits and therefore set $\theta_p\equiv\pi/2$ and  $u^\theta\equiv 0$. On the equatorial plane, the background Kerr metric takes the form 
\begin{align}
\bar g_{\mu\nu}dx^\mu dx^\nu = & -f(r)dt^2+\frac{r^2}{\Delta}dr^2-\frac{4a M}{r}dtd\varphi \nonumber\\ 
&+\left(r^2+a^2+\frac{2a^2M}{r}\right)d\varphi^2,    
\end{align} 
where $f(r):=1-2M/r$ and $\Delta(r) :=r^2-2Mr+a^2$. We adopt a convention whereby $u_\varphi>0$ and $-M \leq a \leq M$, with $a>0$ ($a<0$) representing prograde (retrograde) orbits.

We define 
\begin{align}
&E  := -u_t=-\bar g_{tt}(r_p) u^t-\bar g_{t\varphi}(r_p) u^\varphi, \\ 
&L :=u_\varphi=\bar g_{t\varphi}(r_p)u^t+ \bar g_{\varphi\varphi}(r_p)u^\varphi, 
\end{align}
which for $\varepsilon \to 0$ become the conserved geodesic energy and angular momentum (per $m_p$). The normalization condition $\bar g_{\mu\nu} u^\mu u^\nu=-1$ with respect to the (Kerr) background primary metric $\bar g_{\mu\nu}$ then reads 
\begin{align} \label{preu.u=-1}
    \left( \frac{\dot r_p}{r_p^2}\right)^2 &= E^2- V(r_p;E,L),
\end{align}
with the effective potential 
\begin{align} \label{V}
    V(r;E,L) := f(r) +\frac{a^2(1-E^2)+L^2}{r^2}-\frac{2M(L-aE)^2}{r^3}.
\end{align}
Here we have introduced the Mino time $\lambda$ as a new parameter along the equatorial orbit, satisfying $d\lambda/d\tau=r_p^{-2}$, with an overdot denoting $d/d\lambda$. We note that the primary mass $M$ sets a single common scale for all quantities with dimensions of length, time, or mass. For notational simplicity we henceforth a-dimensionalize all such quantities using the appropriate power of $M$, and set $M=1$.   
 
The normalization condition \eqref{preu.u=-1} is a quadratic polynomial equation in $E$. Solving it for $E$ and selecting the
future-directed branch, for which $u^t>0$ outside the horizon,
gives
\begin{align} \label{u.u=-1}
E= \frac{2a L + \sqrt{\bar g_{\varphi\varphi}(r_p) \dot r_p^2 + r_p^2 (L^2+\bar g_{\varphi\varphi}(r_p))\Delta(r_p)}}{r_p\bar  g_{\varphi\varphi}(r_p)}. 
\end{align}
In the Schwarzschild case, $a=0$, the radial potential does not depend upon the energy $E$ and the normalization condition can be more simply written as 
$E = \sqrt{\left(\dot r_p/r_p^2\right)^2+V(r_p ; L)}$ with $V(r;L):=f(r)(1+L^2/r^2)$.

We discuss the dynamics of the above system in the context of gravitational self-force theory, where the equations of motion read \cite{Pound:2021qin}
\begin{subequations}
\label{EOM}
\begin{align}
 \label{Edot=F_t}
\dot{E}/r_p^2&=-F_t,\\
    \label{Ldot=F_varphi}
\dot{L}/r_p^2&=F_\varphi,\\
\label{radialEoM}
r_p^{-2}\frac{d}{d\lambda}\left(r_p^{-2}\dot r_p\right) &= -\frac{1}{2}\partial_{r_p} V(r_p;E,L) + F^r.
\end{align}
\end{subequations}
Here $F^\alpha := u^\mu \bar \nabla_\mu u^\alpha$  is the gravitational self-acceleration (self-force per $m_p$, defined with respect to the background Kerr metric of covariant derivative $\bar\nabla_\mu$), whose leading term is proportional to the small mass ratio $\varepsilon$. 
The evolution equations preserve the normalization condition (\ref{u.u=-1})
by virtue of $u^\alpha F_\alpha=0$  together with $F^\theta\equiv 0$ (implied from symmetry).  The radial equation \eqref{radialEoM} can also be recovered by
differentiating the normalization condition and using the
evolution equations for $E$ and $L$.

The orthogonality condition between the self-force and four-velocity can be written in the form  
\begin{align}\label{F.u=0}
F_t+\Omega F_\varphi =- F_r \frac{\dot r_p}{u^t r_p^2},
\end{align}
where $u^t=dt_p/d\tau$ and $\Omega :=u^\varphi/u^t=d\varphi_p/dt$ are, respectively, the (instantaneous) redshift and angular velocity. These two are related to $E$ and $L$ via
\begin{align} \label{eq:U and Omega}
u^t = -\bar g^{tt}E+\bar g^{t\varphi}L, \qquad \Omega = \frac{-\bar g^{t\varphi}E+\bar g^{\varphi\varphi}L}{-\bar g^{tt}E+\bar g^{t\varphi}L}.
\end{align}

Up to an initial azimuthal phase---say, $\varphi_p(\lambda=0)$---the phase space of the above system is a 3-dimensional manifold with coordinates $(L,r_p,\dot r_p)$. At each point in this phase space, $E$ is determined from the normalization condition \eqref{u.u=-1}. [Note that $(L,E,r_p)$ are not good coordinates on the phase space, since they determine $\dot{r}_p$ only up to a sign.]

\subsection{Separatrix}

In the geodesic limit, the parameter-space separatrix between bound orbits and orbits  that are captured by the black hole is formed by homoclinic orbits asymptotic to unstable circular geodesics
\cite{Levin:2008yp,Perez-Giz:2008ajn}. Each homoclinic orbit
shares its energy and angular momentum with its associated
circular orbit. The phase-space projection onto the $(E,L)$ plane
therefore defines a single critical curve, which can be
parametrized by the radius $r_\star$ of the unstable circular
orbit. In the notation of \cite{Compere:2021bkk}, the root system of the radial motion in the critical case is given by $\vert + \bullet \hspace{-3pt}\bullet + \bullet - \rangle$.

Under the effect of radiation reaction, there no longer exist precisely homoclinic solutions of the equations of motion (although solutions that remain approximately homoclinic over a radiation-reaction timescale can be constructed via fine-tuning \cite{Gundlach:2012aj}). However, exact homoclinic solutions do exist even at nonzero mass ratio, if one considers only the effect of the conservative self-force, ignoring its dissipative piece. Such a construction will prove useful for our purposes here. Let us thus define the self-force-perturbed separatrix, again parametrized by radius $r_\star$, as the parameter-space curve separating between bound and plunging solutions of 
Eqs.\ (\ref{EOM}) where the full self-force $F^\alpha$ is replaced by its conservative piece $F^\alpha_{\rm cons}$.
Since the perturbed separatrix is formed by (nongeodesic) homoclinic orbits asymptotic to (nongeodesic) unstable circular orbits, it can be identified in the $(E,L)$ parameter space by considering the appropriate branch of solutions to the circularity conditions
\begin{align}
\label{sep_def}
\dot r_p=0=\ddot r_p.
\end{align}
Under these conditions, the conservative equations of motion become 
\begin{subequations}\label{eqsV}
\begin{align}
\dot{E}=0,\quad&\dot{L}=0, \\
V(r_\star;E,L)&=E^2, \label{eq:circ1}\\
\left.\partial_r V(r;E,L)\right|_{r=r_\star}
&=2\accentset{\circ}{F}^r(r_\star),\label{eq:circ2}
\end{align}    
\end{subequations}
where an over-circle denotes the (constant) value of a self-force component along a circular orbit, and we have used $\accentset{\circ}{F}_t^{\rm cons}\equiv 0$, $\accentset{\circ}{F}_\varphi^{\rm cons}\equiv 0$ and $\accentset{\circ}{F}^r_{\rm cons}\equiv \accentset{\circ}{F}^r$ \cite{Barack:2007tm}.
Note that, at leading order in $\varepsilon$, the required radial self-force can be evaluated on the corresponding background circular geodesic.

The algebraic relations \eqref{eq:circ1} and \eqref{eq:circ2} can be explicitly inverted to obtain $E$ and $L$ in terms of $r_\star$ (and the self-force) along the perturbed separatrix, but the general expressions are rather unwieldy and we will not give them here, except in the Schwarzschild case, where one finds
\begin{subequations}\label{Estar&Lstar}
\begin{align}
E=E_\star(r_\star ;  \varepsilon,a=0) &=\frac{\sqrt{r_\star-2}\sqrt{r_\star-2-r_\star^2 \, \accentset{\circ}{F}^r(r_\star)}}{\sqrt{r_\star^2-3r_\star}},\\ \label{L_star}
L=L_\star(r_\star ;\varepsilon,a=0) &=\frac{r_\star \sqrt{1-r_\star^2 \,\accentset{\circ}{F}^r(r_\star)}}{\sqrt{r_\star-3}}.
\end{align}    
\end{subequations}
The functions $E_\star(r_\star;\varepsilon)$ and
$L_\star(r_\star;\varepsilon)$ form a parametric representation  of the separatrix in the $(E,L)$ plane, which we can also express as $L=L_\star(E)$ or $E=E_\star(L)$. 

In this work we are interested in scenarios where the radiative evolution of the system ends with the secondary object being captured by the primary black hole. Given particular initial conditions, a solution $(E(\lambda),L(\lambda))$ to the equations of motion \eqref{u.u=-1}--\eqref{EOM} describes a trajectory in the 2-dimensional parameter space of equatorial geodesic orbits in Kerr spacetime. If the evolution ends with a capture, the trajectory $(E(\lambda),L(\lambda))$ will at some moment intersect the separatrix curve $(E,L)=(E_\star(r_\star ; \varepsilon),L_\star(r_\star ; \varepsilon))$.
This is the \emph{separatrix crossing} time, which we set to occur at $\lambda=0$:
\begin{align}
    \lambda=0: \text{(Mino) time of separatrix crossing.}
\end{align}
The separatrix crossing occurs at particular values of $E_\star$ and  $L_\star$ determined by a single reference  radius $r_\star$ as 
\begin{align}
E(0)&=E_\star(r_\star;\varepsilon), \nonumber\\
L(0)&=L_\star(r_\star;\varepsilon).
\end{align}

It is important to clarify that, even though (\ref{Estar&Lstar}) are solutions of Eq.~(\ref{sep_def}), the latter is {\it not} generally satisfied at separatrix crossing: 
the radial velocity $\dot r_p(\lambda)$ does not generically vanish then, and in general
\begin{equation} \label{r_p^star}
r_p^\star := r_p(0) \ne r_\star.
\end{equation}
An unstable circular orbit and its associated homoclinic
orbit share the same energy and angular momentum, even though
the latter undergoes a radial excursion. 
Consequently, reaching the critical reference values $(E_\star,L_\star)$
does not require the particle to be at the reference radius  $r=r_\star$ or to have
vanishing radial velocity. The particle's actual position and
direction of radial motion at separatrix crossing depend
on initial conditions set at the end of the radiative inspiral.
This distinction between the reference radius $r_\star$ and the particle's position $r_p^\star$ at the separatrix crossing is essential and has important dynamical implications, as we shall discuss later. 

\begin{figure}[htb]
    \centering

\begingroup
\definecolor{onsetmagenta}{RGB}{165,62,120}%
\definecolor{orbitgreen}{RGB}{27,118,85}%
\resizebox{\linewidth}{!}{%
\begin{tikzpicture}[
  x=1.15cm, y=1.15cm,
  font=\fontsize{9}{10.8}\selectfont,
  line cap=round, line join=round,
  guide/.style={gray!65, line width=.35pt, dash pattern=on 1.5pt off 2pt},
  potential/.style={line width=1pt},
  orbit/.style={orbitgreen, line width=1.05pt},
  axis/.style={line width=.65pt, -{Stealth[length=4.1pt,width=3.4pt]}},
  radius label/.style={anchor=base, yshift=-11pt, inner sep=0pt,
                       font=\fontsize{9}{10.8}\selectfont}
]
\def\rstar{1.70001741}
\def\rsharp{2.20002382}
\def\rpstar{4.80006237}
\def\Estarsq{3.05004047}
\def\Esharpsq{2.68502461}
\def\Vsharp{2.37002461}

\draw[guide] (0,3.75) -- (6.60,3.75);
\draw[guide] (0,\Estarsq) -- (\rpstar,\Estarsq);
\draw[guide] (0,\Esharpsq) -- (\rsharp,\Esharpsq);
\draw[guide] (\rstar,0) -- (\rstar,\Estarsq);
\draw[guide] (\rsharp,0) -- (\rsharp,\Vsharp);
\draw[guide] (\rpstar,1.40) -- (\rpstar,\Estarsq);

\draw[potential] (0,0)
  .. controls (0.38000905,1.85002876) and (0.98000749,\Estarsq) .. (\rstar,\Estarsq)
  .. controls (2.60003784,\Estarsq) and (3.30004349,1.85002876) .. (4.20004875,1.85002876)
  .. controls (4.90005405,1.85002876) and (4.90005405,3.60005065) .. (6.60008769,3.70004234);
\draw[potential,onsetmagenta] (0,0)
  .. controls (0.38000905,1.75002119) and (1.28001395,\Vsharp) .. (\rsharp,\Vsharp)
  .. controls (2.85004087,\Vsharp) and (3.30004349,1.70001741) .. (4.05005258,1.70001741)
  .. controls (4.78005810,1.70001741) and (4.98005735,3.45003931) .. (6.60008769,3.67004353);

\draw[orbit,-{Stealth[length=5pt,width=3.8pt]}] (\rpstar,\Estarsq)
  .. controls (4.12399203,\Estarsq) and (3.12655124,2.83570681) .. (\rsharp,\Esharpsq)
  .. controls (2.03016602,2.65740044) and (1.86269154,2.62927248) .. (\rstar,2.60138441)
  .. controls (1.45001439,2.56138999) and (1.27001976,2.53139118) .. (1.20702564,2.52027162);
\fill[orbitgreen] (\rpstar,\Estarsq) circle[radius=1.65pt];
\fill[orbitgreen] (\rsharp,\Esharpsq) circle[radius=1.65pt];
\node[above,inner sep=5pt] at (\rpstar,\Estarsq) {$\lambda=0$};

\draw[orbitgreen,line width=.6pt,
      {Stealth[length=3.1pt,width=2.5pt]}-{Stealth[length=3.1pt,width=2.5pt]}]
  (\rsharp,\Vsharp) -- (\rsharp,\Esharpsq-.045);
\draw[orbitgreen,line width=.3pt]
  (\rsharp,\Vsharp) -- (2.31,1.90) -- (2.36,1.90);
\node[orbitgreen,anchor=west,inner sep=0pt,font=\fontsize{8}{9.6}\selectfont]
  at (2.40,1.90) {$O(\varepsilon)$};

\draw[axis] (0,0) -- (6.75,0);
\draw[axis] (0,0) -- (0,4.06);
\node[above,inner sep=2pt] at (0,4.06) {$V,\ E^2$};
\node[right,inner sep=2pt] at (6.75,0) {$r$};
\node[left,inner sep=5pt] at (0,3.75) {$1$};
\node[left,inner sep=5pt] at (0,\Estarsq+.035) {$E_\star^2$};
\node[left,inner sep=5pt] at (0,\Esharpsq-.035) {$E^2(\lambda_\#)$};

\foreach \x/\radius in {\rstar/{r_\star},\rsharp/{r_\#},\rpstar/{r_p^\star=r_p(0)}} {
  \draw[line width=.65pt] (\x,-.05) -- (\x,.05);
  \node[radius label] at (\x,0) {$\radius$};
}

\draw[potential] (3.75,1.13) -- (4.17,1.13);
\node[anchor=west,inner sep=0pt] at (4.28,1.13) {$V(r;L_\star)$};
\draw[potential,onsetmagenta] (3.75,.72) -- (4.17,.72);
\node[anchor=west,inner sep=0pt] at (4.28,.72) {$V(r;L(\lambda_\#))$};
\draw[orbit] (3.75,.31) -- (4.17,.31);
\node[anchor=west,inner sep=0pt] at (4.28,.31) {$E^2(\lambda)$};
\end{tikzpicture}%
}%
\endgroup

    \caption{\justifying
Heuristic description of the orbital evolution from separatrix crossing to the onset of plunge in Schwarzschild spacetime.
The black and magenta curves show the effective potentials
$V(r;L_\star)$ and $V(r;L(\lambda_\#))$ at separatrix crossing and the onset of plunge, respectively.
The green curve traces $(r_p(\lambda),E^2(\lambda))$, with its
arrow indicating the direction of increasing Mino time $\lambda$.
At separatrix crossing, $\lambda=0$, the energy and angular
momentum reach their critical reference values $E_\star,L_\star$, and the
particle is at radius $r_p^\star$, which is generally {\em larger} than the radius of the peak of the effective potential at $r_\star$.
Radiation reaction subsequently removes energy from the orbit, but
angular-momentum loss also lowers the potential barrier and
shifts its peak outward. Typically the particle crosses the peak with excess energy and inward radial velocity of $O(\sqrt{\varepsilon})$.
The ``onset of plunge'' is defined as the moment $\lambda_\#$ when the radial acceleration $d^2r_p/d\tau^2$ vanishes, and the corresponding radius is denoted by $r_\#:=r_p(\lambda_\#)$.
The vertical green arrow at $r_\#$ marks the positive gap
$E^2(\lambda_\#)-V(r_\#;L(\lambda_\#))=O(\varepsilon)$.
The radial shift and energy gap are exaggerated for clarity; offsets of order $\varepsilon$ between the marked radii and the extrema of the background potential are not resolved.
}
    \label{fig:potential}
\end{figure}
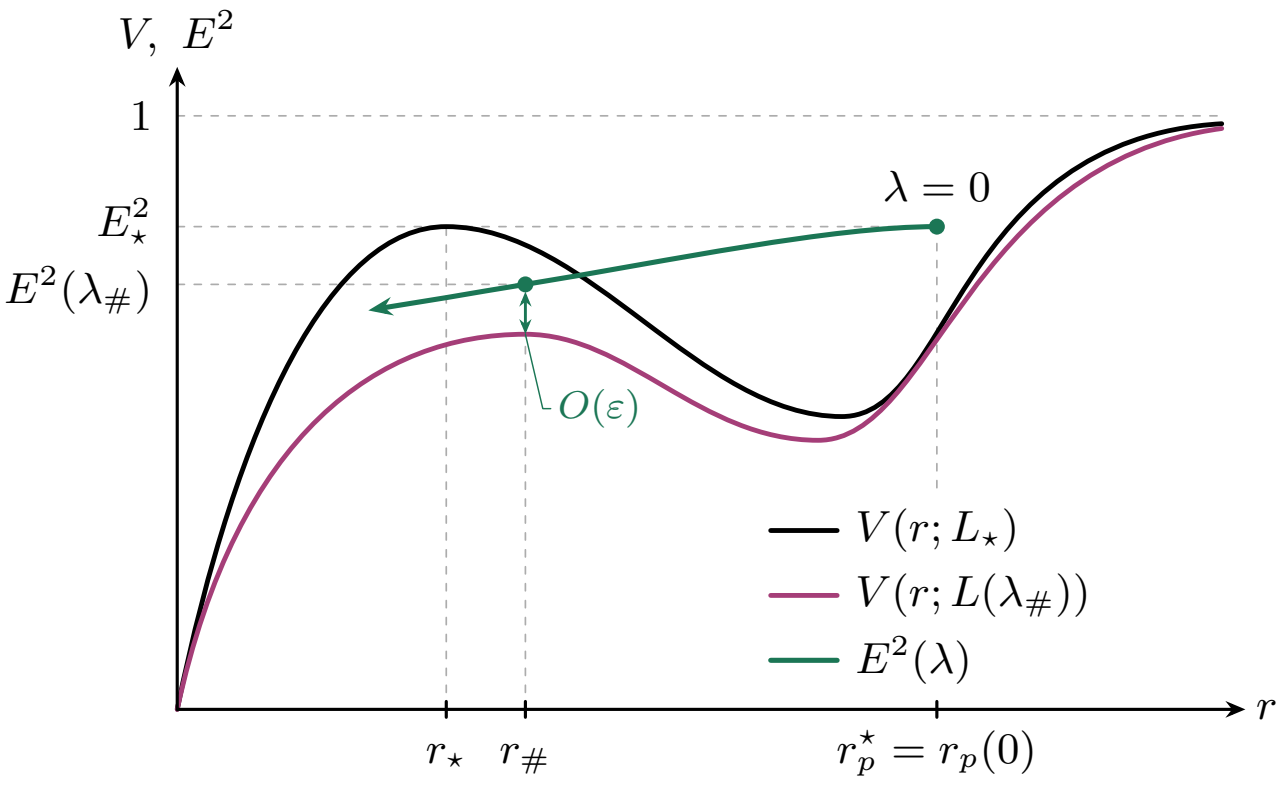

In Figure \ref{fig:potential} we schematically illustrate the dynamics of transition across the separatrix in the language of the effective potential. The figure also summarizes the various notations introduced so far as well as additional notation to be introduced further below. 

We note that, {\it a priori}, there is no guarantee that the separatrix crossing, as defined above, is a unique event in the lifetime of any particular inspiral-capture process. One cannot {\it a priori} rule out the possibility that the condition $L=L_\star(E)$ is met more than once, with the particle ``threading'' through the separatrix any number of times before the ultimate plunge. Indeed, the fact that the condition involves the gauge-dependent quantities $L$ and $E$ (whose values depend on the gauge in which the local self-force is expressed) suggests that one should be able to arrange for such multiple crossings simply through gauge manipulation. 
In the rest of this work we shall {\it assume} that a gauge can be (and is) chosen in which the separatrix is crossed once and only once, at a unique time $\lambda=0$. Moreover, we assume $r_p^\star\geq r_\star$ at the single separatrix crossing, i.e.~that the crossing occurs at a radius {\it greater} than that of the effective potential peak at the moment of crossing. 
In Sec.~\ref{sec:scalar} we return to the question of multiple separatrix crossings and explore it in the example of a scalar-field toy model, where full self-force information is available (and where there is no gauge ambiguity). 

\subsection{Small-$\varepsilon$ expansion}

Let us now describe the dynamics close to the separatrix in perturbation theory at small $\varepsilon$.  At leading order, i.e.~for $\varepsilon\to 0$, the separatrix is determined from the geodesic relations
\begin{align}\label{defEG}
E&=E^{G}_\star(r_\star)=\frac{(r_\star-2)\sqrt{r_\star}+ a}{\sqrt{(r_\star-3)r_\star^2+ 2ar_\star^{3/2}}},\\ 
L&=L^{G}_\star(r_\star)= \frac{r_\star^2- 2a \sqrt{r_\star}+a^2}{\sqrt{(r_\star-3)r_\star^2+ 2ar_\star^{3/2}}}. 
\end{align}
The radius $r_\star$ is then a double root of $E^2-V(r_\star,E,L)$ in the range $r_{\rm MB} < r_\star \leq r_{\rm ISCO}$, where $r_{\rm MB}$ is the radius of the marginally bound circular equatorial orbit,
\begin{align}
r_{\rm MB}:=(1+\sqrt{1 - a})^2   
\end{align}
(equal to 4 for $a=0$),  and $r_{\rm ISCO}$ is the ISCO radius, given by 
\begin{align}
&r_{\rm ISCO}:=3+Z_2-\text{sign}(a) \sqrt{(3-Z_1)(3+Z_1+2Z_2)}, \\
&Z_1 :=1+(1-a^2)^{1/3}[(1+a)^{1/3}+(1-a)^{1/3}],\\
&Z_2:=\sqrt{3a^2+(Z_1)^2}
\end{align}
(equal to 6 for $a=0$), where a triple root occurs. The root system for $r_\star=r_{\rm ISCO}$ therefore degenerates from $\vert + \bullet \hspace{-3pt}\bullet + \bullet - \rangle$ to $\vert + \bullet \hspace{-3pt}\bullet \hspace{-3pt} \bullet \;- \rangle$. 
The other physically relevant root of $E^2-V(r_\star,E,L)$, which is a simple root, is the geodesic apoapsis radius 
\begin{align}\label{rGa}
r_{\rm ap}:=\frac{2r_\star(\sqrt{r_\star} - a)^2}{(r_\star-4)r_\star + 4a\sqrt{r_\star}-a^2}\geq r_\star,
\end{align}
with an equality occurring only at the ISCO, where all roots coincide. 

The peak of the effective potential at $r_\star$ defines a Lyapunov exponent with a characteristic (Mino) timescale 
\begin{align}\label{def:Gamma}
 \Gamma_\star(r_\star) &=\left. \frac{r_\star^{-2}}{\sqrt{-\frac{1}{2} \partial_r^2 V(r,E_\star,L_\star)}}\right\vert_{r=r_\star} \nonumber \\ 
 &= \sqrt{\frac{r_\star-3+ 2 a/\sqrt{r_\star}}{r_\star (6-r_\star) - 8a\sqrt{r_\star}+3a^2}}\ .     
\end{align}
This is the instability timescale associated with the unstable circular orbit, 
and it will play a role in what follows.  We have $\Gamma_\star \to \infty$ in the ISCO limit $r_\star \to r_{\rm ISCO}$, as the denominator appearing inside the square root in Eq. \eqref{def:Gamma} admits the ISCO radius as a zero. Note that the argument of the square root is always non-negative. 

Considering next $O(\varepsilon)$ corrections, the expansion of Eqs.~(\ref{Estar&Lstar}) takes the form
\begin{subequations}\label{circ}
\begin{align}
  E_\star(r_\star ; \varepsilon) &=E^{G}_\star(r_\star) + \Omega_\star \delta L_\star(r_\star) \varepsilon + O(\varepsilon^2),\label{circa} \\    
L_\star(r_\star ; \varepsilon) &=L^{G}_\star(r_\star) + \delta L_\star(r_\star) \varepsilon + O(\varepsilon^2), \label{Lstar}
\end{align}    
\end{subequations}
where 
\begin{align}\label{Omega}
    \Omega_\star(r_\star)=\frac{dE^G_\star/dr_\star}{dL^G_\star/dr_\star} =  (r_\star^{3/2} + a)^{-1}
\end{align}
are the orbital frequencies of the prograde and retrograde circular geodesic of radius $r_\star$, and
\begin{align}
\delta L_\star(r_\star) = - \frac{r_\star^{7/4}}{2\Omega_\star\sqrt{(r_\star-3)\sqrt{r_\star}+ 2 a}}\, 
\tilde F^{r}(r_\star).
\end{align}
Here we have introduced $\tilde F^{r}:=\lim_{\varepsilon\to 0}\accentset{\circ}{F}^r/\varepsilon$. 
Equations (\ref{circ}) describe the values of $E$ and $L$ at the moment of separatrix crossing, $\lambda=0$, including the leading-order (conservative, gauge-dependent) correction from the self-force. The radiative evolution of these quantities near the separatrix crossing is obtained as a solution of Eqs.~(\ref{Edot=F_t}) and (\ref{Ldot=F_varphi}) with initial conditions at $\lambda=0$:
\begin{subequations}\label{LEevol}
\begin{align}
E(\lambda;\varepsilon) &= E^{G}_\star(r_\star)+ \left[\Omega_\star\delta L_\star(r_\star)+ \Delta E( \lambda)\right] \varepsilon 
 +O(\varepsilon^2), \label{expLE} \\
L(\lambda;\varepsilon) &=L^{G}_\star(r_\star)+ \left[\delta L_\star(r_\star)+  \Delta L( \lambda) \right]\varepsilon 
 +O(\varepsilon^2), \label{expLL}
 \end{align}
\end{subequations}    
where 
\begin{align}\label{def:Delta E and L}
\Delta E( \lambda) &= -\int^\lambda_{0}d\lambda \, r_p^2(\lambda)\tilde F_t(\lambda), \nonumber\\
\Delta L( \lambda) &= \int^\lambda_{0}d\lambda \,r_p^2(\lambda)\tilde F_\varphi(\lambda).
\end{align}
Here we have introduced $\tilde F_\alpha:=\lim_{\varepsilon\to 0}F_\alpha/\varepsilon$.  

At this point it is useful to define an evolving {\it reference circular orbit}, with radius $r_c(\lambda ; \varepsilon)$ given as a solution to
\begin{align}\label{eq:refrc}
 L_\star(r_c(\lambda ; \varepsilon) ; \varepsilon)&=L(\lambda ; \varepsilon),
 \qquad r_c(0 ; \varepsilon)=r_\star .
\end{align}
Substituting from Eqs.~(\ref{Lstar}) and (\ref{expLL}) and then expanding in $\varepsilon$ at fixed $\lambda$ gives
\begin{align}\label{driftrc}
 r_c(\lambda ; \varepsilon)&=r_\star
 +\varepsilon\frac{\Delta L(\lambda)}{(L^G_\star)'(r_\star)}
 +o(\varepsilon).
\end{align}
On the unstable branch we have $(L_\star^G)'(r_\star)<0$, so a loss of angular
momentum moves the circular reference orbit outwards.

 Under our assumptions, the separatrix crossing at $\lambda=0$ is followed immediately (i.e., within a single epicyclic period) by a transition to plunge, with the particle ``climbing over the top'' of the effective potential and commencing its final plunge to the black hole. As already mentioned, we define the {\em onset of plunge} as the instance $\lambda_{\#}(\varepsilon) \geq 0$ at which the particle's inward radial velocity is minimal, i.e.\ the point of effective radial force equilibrium:  
\begin{align}\label{defrstar}
\frac{d^2 r_p}{d\tau^2}\Big\vert_{\lambda=\lambda_\#} = 0. 
\end{align}
At the corresponding radius $r_\#(\varepsilon):=r_p(\lambda_\#(\varepsilon))$, the radial equation
of motion~\eqref{radialEoM} and the $u_\alpha u^\alpha=-1$ normalization \eqref{preu.u=-1} give exactly
\begin{subequations}
\begin{align}\label{eq:radial-balance-onset}
 \accentset{\circ}F^r(r_\#)&=\frac{1}{2} \partial_r V\bigl(r_\#;E(\lambda_\#),L(\lambda_\#)\bigr), \\
 v_\#^2 &= r_\#^4\left[E^2(\lambda_\#) -V(r_\#,E(\lambda_\#),L(\lambda_\#))\right], \label{velocitysharp}
\end{align}    
\end{subequations}
where $\varepsilon$ dependency is suppressed. At the onset of plunge, the trajectory crosses the circular reference orbit $r_\#(\varepsilon)=r_c(\lambda_\# ; \varepsilon)$ but with a non-zero velocity $v_\#(\varepsilon) := \dot r_p(\lambda_\# ; \varepsilon)$.  
We emphasize that the value of $\lambda_\#$ depends on $\varepsilon$, and point out that, as we shall see below, $\lambda_\#$ diverges as $\sim \log\varepsilon$ for $\varepsilon\to 0$. The value of $L$ at the onset of plunge, $L(\lambda_\#)=L(0)+\int_0^{\lambda_\#}r_p^2F_\varphi d\lambda$, differs from $L(0)$ by an amount of $O(\varepsilon \log\varepsilon )$. Consequently, using  $r_\#=r_c(\lambda_\#)$, we get from Eq.~(\ref{driftrc})
\begin{equation}
r_\#(\varepsilon)=r_\star+O(\varepsilon\log\varepsilon).
  \label{ronset}
\end{equation}

As we shall see, the particulars of the transition dynamics across the separatrix depend on initial conditions set at the end of the  inspiral.

\section{Stages of the radiative evolution}
\label{sec:epochs}

For generic eccentric orbits, it is useful to identify four consecutive (but partially overlapping) stages in the orbital evolution:
\begin{enumerate}
    \item Inspiral and separatrix crossing ($\lambda \leq 0$)
    \item Final approach $(0 \leq \lambda < \lambda_\#)$
    \item Transition to plunge ($ |\lambda-\lambda_\#| \ll \Gamma_\star  \vert \log \varepsilon\vert$)
    \item Plunge $(\lambda > \lambda_\#)$
\end{enumerate}
 In what follows we describe in detail each stage in turn, and in Sec.~\ref{sec:composite} we will explain how they can all be combined to form a complete description of the inspiral-capture process. In order to avoid notational clutter, we remove $\varepsilon$ from the argument of the various $\varepsilon$-dependent functions, except where this is essential for clarity. 

\subsection{Stage 1: Inspiral and separatrix crossing}
\label{sec:stage1}

The two-timescale dynamics of adiabatic inspiral has been described extensively in the literature, also with eccentricity; see e.g. \cite{VanDeMeent:2018cgn,Katz:2021yft}. The inspiral stage is characterized by the existence of three distinct real roots of the polynomial
\begin{align}\label{3roots}
E^2-&V(r_p;E,L)= 
\nonumber\\
&(E^2-1)\left(1-\frac{r_{\rm ap}}{r_p}\right)\left(1-\frac{r_{\rm pe}}{r_p}\right)\left(1-\frac{r_3}{r_p}\right),
\end{align}
where $r_{\rm ap} = p/(1-e)$ is the apoapsis and $r_{\rm pe} = p/(1+e)$ the periapsis of the bound orbit in a Keplerian-like parametrization whereby 
\begin{align}\label{rp}
r_p(\lambda) = \frac{p(\lambda)}{1+e(\lambda) \cos\psi_r(\lambda)},
\end{align}
with $p$ and $e$ providing relativistic notions of (slowly evolving) semilatus rectum and eccentricity, respectively.
The order of the roots in Eq.~(\ref{3roots}) is $r_3 < r_{\rm pe} \leq r_{\rm ap}$. In this paper we take the domain of the anomaly phase $\psi_r$ to be
\begin{align}
    -\pi<\psi_r\leq\pi, 
\end{align}
with $\psi_r=0$ the periastron, $\psi_r=\pi$ the apastron, and 
${\rm sign}(\psi_r)={\rm sign}(\dot{r}_p)$.
This is a choice of convenience, the motivation for which should become clear later. 

One can solve for $(E,L)$ in terms of $(e,p)$. The explicit relations for general $a$ are given, e.g., in \cite{Schmidt:2002qk}. Their Schwarzschild limits are
\begin{align}
E(p,e;a=0) &= \sqrt{\frac{(p-2)^2-4e^2}{p(p-3-e^2)}},\\ 
L(p,e;a=0) &=\sqrt{\frac{p^2}{p-3-e^2}}  .
\end{align}
The root $r_3$ in Eq.~(\ref{3roots}) is then given by 
\begin{align}
 r_3 = \frac{2(1-e^2)(a E-L)^2}{p^2 (1-E^2)}=\frac{2p}{p-4}+O(a). 
\end{align}
The pair $(e,p)$ provides a parametrization alternative to $(E,L)$, which is valid down to the separatrix, where it fails (in the sense that the Jacobian of the transformation between $E,L$ and $p,e$ becomes singular there). 

At the separatrix itself, one finds
\begin{align} \label{pses}
p(\lambda=0)=:p_\star(r_\star) &=\frac{4r_\star (\sqrt{r_\star}-a)^2}{r_\star^2-2r_\star+a^2} +O(\varepsilon) ,\nonumber \\  
e(\lambda=0)=:e_\star(r_\star) &= \frac{-r_\star^2+6r_\star-8a \sqrt{r_\star}+3a^2}{r^2_\star-2 r_\star + a^2} +O(\varepsilon).
\end{align}  
The radius $r_p^\star=r_p(0)$ at separatrix crossing then reads
\begin{align}\label{rpsir}
r^\star_p(r_\star,\psi_{r\star}):=\frac{p_\star}{1+e_\star \cos \psi_{r\star}}.  
\end{align}
This defines the relativistic anomaly at separatrix crossing, $\psi_{r\star}=\psi_r(0)$ (hereafter ``crossing phase''), which will play an important role in what follows. This phase can be explicitly deduced from $r_\star$ together with $r_p^\star$ and the sign 
\begin{align}\label{sstar}
s_{\star} := \text{sign}(\dot r_p(0)) = \text{sign}(\psi_{r\star})
\end{align}
(with $s_\star=+1$ at apastron, $\psi_{r\star}=\pi$),
via
\begin{align}\label{psistar}
\psi_{r\star} = s_{\star}\, \text{arccos}\left(\frac{p_\star-r_p^\star}{r_p^\star e_\star} \right).
\end{align}
Finally, the (Mino-time) radial velocity at separatrix crossing is obtained using Eq. \eqref{preu.u=-1}: 
\begin{align}
\dot{r}_p(0)=s_{\star}\,  {r^\star_p}^2 \sqrt{(E^G_\star)^2-V(r^\star_p,E^G_\star,L^G_\star)}
+O(\varepsilon).  
\label{vstar}
\end{align}
Equations~\eqref{rpsir} and~\eqref{vstar} explicitly determine the radial
position and velocity at separatrix crossing, at leading order
in $\varepsilon$, from the pair $(r_\star,\psi_{r\star})$.

This leading-order description becomes insufficient when the separatrix
crossing occurs very close to periastron, i.e.~for very small $|\psi_{r\star}|$. To identify the regime in question, consider the expansion of Eq.~\eqref{vstar} in $r_p^\star-r_\star$ at fixed $r_\star$: at leading order, one finds
\begin{align}
\dot{r}_p(0)&\simeq
s_\star(r_p^\star-r_\star)/\Gamma_\star+O(\varepsilon)
\nonumber\\
 &\simeq\frac{s_\star r_\star e_\star}{2(1+e_\star)\Gamma_\star}\psi_{r\star}^{\,2}
+O(\varepsilon),
 \label{eq:crossing-small-phase}
\end{align}
where in the second line we have expanded $r_p^\star-r_\star$ to leading order in $\psi_{r\star}$ using \eqref{rpsir}.
Thus, when $|\psi_{r\star}|\lesssim\sqrt{\varepsilon}$, the
separatrix crossing velocity is $O(\varepsilon)$ or smaller,
and the corrections omitted in Eq.~\eqref{vstar} need to be examined explicitly. In particular, one has to take into account the outward radiative drift of the circular reference orbit defined in Eq.~\eqref{eq:refrc}, which, as can be seen from Eq.~\eqref{driftrc}, has Mino-time velocity $\dot r_c=O(\varepsilon)$ comparable to the crossing velocity. 

We shall restrict the following analysis to generic crossing phases
satisfying $|\psi_{r\star}|\gg\sqrt{\varepsilon}$. Within this
regime, $(r_\star,\psi_{r\star})$ specifies the leading-order
initial data for the subsequent evolution. We shall comment on 
the non-generic small-phase regime separately in Sec.~\ref{sec:conclusion}.

\subsection{Stage 2: Final approach}
\label{sec:FA}

We define the {\em final approach} as the period of time between the separatrix crossing at $\lambda=0$ and the onset of plunge at $\lambda=\lambda_\#$ (when $d^2r_p/d\tau^2=0$ and $r_p=r_\#$). According to our assumptions, this period of time is always shorter than one radial period. However, it can last a significant amount of time ($\propto \log\varepsilon$) due to prolonged whirl behavior during the transition (this will be discussed in the following subsection). 

During the final approach, the particle's specific energy and angular momentum will change by amounts $\Delta E(\lambda_\#)$ and $\Delta L(\lambda_\#)$, obtained using  Eq.~(\ref{def:Delta E and L}) as integrals over the local self-force. Under our assumption that the separatrix is only crossed once, the final approach must end with a transition to plunge. It follows that, at the end of the final approach, the difference 
$E(\lambda_\#)-E_\star(r_\#)$ is positive, so that the last periastron is ``missed'' and the particle has enough energy to ``climb over the peak'' of the effective potential to commence its final plunge. To calculate the energy surplus at the onset of plunge requires as input the local gravitational self-force acting on the orbit during the final approach. Since the change in orbital parameters during the final approach is generically small [$O(\varepsilon\log\varepsilon)$], at leading order in $\varepsilon$ it suffices to have that self-force input calculated in the geodesic limit, i.e.~along the homoclinic geodesic orbit asymptotic to the unstable circular geodesic of radius $r_\#$. Furthermore, since the difference $r_\#-r_\star$ vanishes in the limit $\varepsilon\to 0$ [cf.~Eq.~\eqref{ronset}], we may instead do our self-force calculations along the reference homoclinic geodesic with asymptotic radius $r_\star$. This is convenient in practice. 

Recall that the initial conditions for the final approach stage are set by the separatrix-crossing radius $r=r_p^\star$ and crossing phase $\psi_r=\psi_{r\star}$. We note that, for a generic value of $\psi_{r\star}$, it is not possible to rely on energy and angular-momentum flux calculations as proxies for the local self-force, since the usual balance relations involve averaging over full epicyclic periods. Using asymptotic fluxes (which are much easier to calculate in practice) is only possible in the special case where $\psi_{r\star}\to 0^+$, i.e.~when the final approach starts at $r_p=r_\star^+$ with a positive radial velocity and lasts a full epicyclic period. In the absence of code for calculating the gravitational self-force along homoclinic orbits, our numerical calculations in Sec.~\ref{sec:composite-waveforms} will thus be restricted to this special case of very small $\psi_{r\star}>0$. But in Sec.~\ref{sec:scalar} we will be able to explore the dependence on $\psi_{r\star}$ for a generic crossing phase using a scalar-field self-force model, for which such code is available.

Let us now describe more precisely the final approach motion in the geodesic limit $\varepsilon\to 0$. 
The radial potential admits a double root at $r=r_\star$ and a larger simple root, the apoapsis, at $r=r_{\rm ap}$ [recall Eq.~\eqref{rGa}]. Between these two radii runs a homoclinic geodesic asymptotic to the double root in both infinite past and infinite future \cite{Levin:2008yp,Perez-Giz:2008ajn,Mummery:2023hlo}. The function $r(\lambda)$ along this homoclinic geodesic has a simple analytical form:
\begin{align}\label{HomEQ}
r_{\langle 0 \rangle}(\lambda ; r_\star)&= r_\star - \frac{r_\star}{1 - \frac{p_\star}{4r_\star e_\star} \left(1+\cosh\left( \frac{\lambda-\lambda_{\rm ap}}{\Gamma_{\star}}\right)\right)} ,
\end{align}
where $e_\star$ and $p_\star$ are given in terms of $r_\star$ in Eq.~\eqref{pses}, and $\Gamma_\star$ from Eq.~(\ref{def:Gamma}) is the instability timescale (inverse of the Lyapunov exponent).
The apoapsis is reached at a certain Mino time $\lambda=\lambda_{\rm ap}$, which can be determined from the condition
\begin{align}
r_{\langle 0 \rangle}(0; r_\star)=r_p^\star ,  \end{align}
giving
\begin{align} \label{eq:lambda apoapsis}
 \lambda_{\rm ap} = 2 \Gamma_\star \,\text{arcsinh}
  \left[\cot \left( \frac{\psi_{r\star}}{2}\right) \right]  . 
\end{align}
As a check, the (Mino-time) radial velocity at separatrix crossing, as computed from Eq.~(\ref{HomEQ}), is 
\begin{equation}
 \dot r_p(0)
 =s_\star\,\frac{r_p^\star(r_p^\star-r_\star)}
 {r_\star\Gamma_\star}
 \cos\left(\frac{\psi_{r\star}}{2}\right),
\end{equation}
 which, one can verify, agrees with Eq.~\eqref{vstar}. The apoapsis time $\lambda_{\rm ap}$ encodes information about the crossing phase $\psi_{r\star}$, and can be used (together with $r_\star$) as an alternative parametrization of the initial conditions for the final approach and transition to plunge.

\subsection{Stage 3: Transition to plunge}
\label{sec:transition}

At the end of the final approach, the particle crosses the radius $r_\#$ with an inward radial velocity $v_\#:=\dot{r}_p(\lambda_\#)<0$ which, as we shall see below, scales as $\varepsilon^{1/2}$. Because this radial velocity is small, the particle lingers for a while around the transition radius $r_\#$ in a near-circular whirl motion. 
We define the {\it transition to plunge} stage as the period of time during which 
\begin{align}\label{transition conditions}
 |\Delta r|\ll 1  \quad\text{and} \quad |\dot{r}_p|\ll 1,
\end{align}
with $\Delta r:=r_p-r_\#$. The section $\Delta r>0$ overlaps with the end of the final-approach stage, and the section $\Delta r<0$ overlaps with the beginning of the plunge (to be discussed in the following subsection). As we shall see, analysis of the dynamics during this overlapping transition stage will allow us to seamlessly connect the final approach to the plunge.
The details of the transition dynamics are completely determined, at leading order, by the background effective potential and the ``transition velocity'' $v_\#$.  

To determine $v_\#$, we start with the excess energy at transition (per $\varepsilon$), given by 
\begin{align}
 \Delta_\#:=&
\lim_{\varepsilon\to 0} \left[E(\lambda_\# ; \varepsilon)-E_\star(r_\#;\varepsilon ) \right]/\varepsilon \nonumber\\
 =&
 \lim_{\lambda\to+\infty}
 \left[\Delta E(\lambda)
       -\Omega_\star\Delta L(\lambda)\right]_{\rm hom} ,
 \label{DeltaStar}
\end{align}
which is evaluated along the homoclinic geodesic of Eq.\ (\ref{HomEQ}). 
To obtain this expression, first expand 
\begin{align}
E_\star(r_\#;\varepsilon)
=&E_\star^G(r_\star)+ (E^G_\star)'(r_\star)(r_\#-r_\star)
\nonumber\\
&+\varepsilon \Omega_\star \delta L_\star(r_\star)+o(\varepsilon) 
\nonumber\\   
=&E_\star^G(r_\star)+ \varepsilon \Omega_\star[\delta L_\star(r_\star)+\Delta L(\lambda_\#)]+o(\varepsilon),
\end{align}
where use is made of Eqs.~\eqref{circa}, \eqref{driftrc} (as applied to $\lambda=\lambda_\#$) and finally \eqref{Omega} to identify $\Omega_\star$. Then subtract this from the particle's energy in Eq.~\eqref{expLE} to obtain the second line of Eq.~\eqref{DeltaStar}.
The quantities $\Delta E$ and $\Delta L$, recall, are the self-force integrals defined in Eq.~(\ref{def:Delta E and L}), with the integration starting from separatrix crossing at $\lambda=0$. At large $\lambda$, when the homoclinic geodesic settles onto a near-circular motion, both integrals $\Delta E$ and $\Delta L$ acquire a secular contribution that diverges linearly in $\lambda$ in the limit $\lambda\to\infty$. However, it can be shown (see, e.g., \cite{Faggioli:2025hff}) that the particular combination of integrals in Eq.~(\ref{DeltaStar}) admits a finite limit: this is essentially a consequence of the fact that $\dot E-\Omega_\star\dot L$ vanishes exponentially in $\lambda$ on approach to $r_\star$.

To keep track of the separate evolutions of $E$ and $L$, it is convenient to define the finite piece 
\begin{equation}
 \Delta L_\star:=\lim_{\lambda\to+\infty}
 \left[\Delta L(\lambda)
       -\lambda \accentset{\circ}{\mathcal F}_L\right]_{\rm hom},
 \label{eq:transition-finite-L}
\end{equation}
where $\accentset{\circ}{\mathcal F}_L:=\lim_{\varepsilon\to 0}[r_\star^2\accentset{\circ}{F}_\varphi(r_\star)/\varepsilon]$ is the Mino-time flux of angular momentum (per $\varepsilon^2$) from a circular orbit of radius $r_\star$. Using this, we can write Eqs.~\eqref{LEevol} near the transition in the form 
\begin{align}
 E(\lambda)={}&E_\star^G
 +\Omega_\star\bigl(L(\lambda)-L_\star^G\bigr)
 +\varepsilon\Delta_\#+o(\varepsilon),
 \label{eq: E on the transition epoch}\\ 
 L(\lambda)={}&L_\star^G
 +\varepsilon\Bigl(\delta L_\star
 +\Delta L_\star+\lambda \accentset{\circ}{\mathcal F}_L\Bigr)
 +o(\varepsilon).
 \label{eq: L on the transition epoch}
\end{align}
These expressions are valid only during the transition, when $|\dot{r}_p|\ll 1$ and $\dot{L}=\varepsilon\accentset{\circ}{\mathcal F}_L+o(\varepsilon)$. 
As shown below, $\lambda=O(\log\varepsilon)$ during the transition, allowing an $O(\varepsilon\vert\log{\varepsilon}\vert)$ change in each of $E$ and $L$ away from their values as separatrix crossing. However, 
the leading logarithmic contribution due to the near-circular motion cancels out in the combination
$E-E_\star^G-\Omega_\star(L-L_\star^G)$, leaving only the
$O(\varepsilon)$ excess $\varepsilon\Delta_\#$ in Eq.~\eqref{eq: E on the transition epoch}. 

At the onset of plunge, the circular reference orbit of Eq.~\eqref{eq:refrc}
has energy $E_\#:=E_\star(r_\#)$ and angular
momentum $L_\#:=L_\star(r_\#)=L(\lambda_\#)$.
Writing $\Delta\lambda:=\lambda-\lambda_\#$, we obtain
\begin{subequations} \label{eq:EL-about-onset}
\begin{align}
 E(\lambda)
 &=E_\#+\varepsilon\Bigl[
 \Delta_\#
 +\Omega_\star \accentset{\circ}{\mathcal F}_L\Delta\lambda
 \Bigr]+o(\varepsilon),\\
 L(\lambda)
 &=L_\#+\varepsilon\accentset{\circ}{\mathcal F}_L\Delta\lambda
 +o(\varepsilon).
\end{align}    
\end{subequations}
Here the reference values $E_\#$ and $L_\#$ absorb the conservative
shift and the secular drift accumulated up to $\lambda_\#$.
At that time, the angular momentum equals $L_\#$, while
the energy exceeds $E_\#$ by
$\varepsilon\Delta_\#+o(\varepsilon)$.
The self-force coefficient $\accentset{\circ}{\mathcal F}_L$ may still be evaluated at $r_\star$: replacing this by $r_\#$ affects only undisplayed higher-order terms.

Given the excess energy $\Delta_\#$, the transition velocity can now be obtained by evaluating Eq.~\eqref{preu.u=-1} at $\lambda_\#$, using $E(\lambda_\#)=E_\#+\varepsilon \Delta_\#$ and $L(\lambda_\#)=L_\#$ and recalling $E^2_\#-V(r_\#;E_\#,L_\#)=0$. The result is 
\begin{align}
 v_\#^2&=r_\#^4 \Big(2 E_\# - \partial_{E_\#} V(r_\#;E_\#,L_\#)\Big)\varepsilon \Delta_\#+o(\varepsilon)
 \nonumber\\
 & = \frac{2r_\star\Delta(r_\star)}
 {\Omega_\star\sqrt{r_\star-3+2a/\sqrt{r_\star}}}
\varepsilon \Delta_\# +o(\varepsilon),
 \label{deltar0sol}
\end{align}
with the choice $v_\#<0$. In the second line we have used Eq.~\eqref{V}, and then replaced $r_\#,E_\#,L_\#$ by $r_\star,E_\star,L_\star$,  tucking the resulting $O(\varepsilon^2\log\varepsilon)$ difference into the $o(\varepsilon)$ error term, before finally substituting for $E_\star$, $L_\star$ and $\Omega_\star$ from Eqs.~\eqref{defEG} and \eqref{Omega}.
Note the result
\begin{align}\label{vscaling}
    v_\# = O(\sqrt{\varepsilon}).
\end{align}

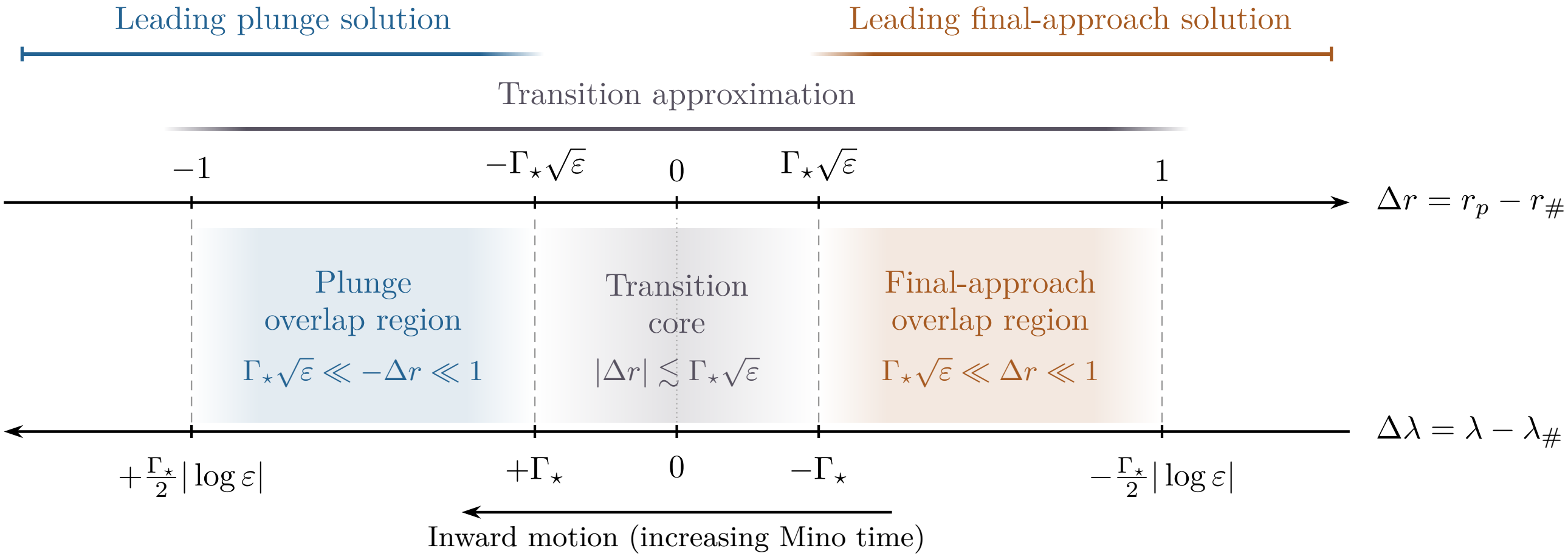
\begin{figure*}[!htb]
\centering
\resizebox{0.98\textwidth}{!}{%
\definecolor{ttpPlunge}{HTML}{246392}
\definecolor{ttpApproach}{HTML}{A65A21}
\definecolor{ttpTransition}{HTML}{575260}
\begin{tikzpicture}[x=1cm,y=1cm,
  every node/.style={font=\small,align=center},
  interval/.style={line width=1pt},
  guide/.style={densely dashed,line width=.45pt,black!40}]

\fill[ttpPlunge]
  ([yshift=-.5pt]-7.15,4.12) rectangle ([yshift=.5pt]-2.15,4.12);
\shade[left color=ttpPlunge,right color=white]
  ([yshift=-.5pt]-2.15,4.12) rectangle ([yshift=.5pt]-1.45,4.12);
\draw[interval,ttpPlunge] (-7.15,4.04)--(-7.15,4.20);
\node[text=ttpPlunge,font=\normalsize] at (-4.30,4.48)
  {Leading plunge solution};
\fill[ttpApproach]
  ([yshift=-.5pt]2.15,4.12) rectangle ([yshift=.5pt]7.15,4.12);
\shade[left color=white,right color=ttpApproach]
  ([yshift=-.5pt]1.45,4.12) rectangle ([yshift=.5pt]2.15,4.12);
\draw[interval,ttpApproach] (7.15,4.04)--(7.15,4.20);
\node[text=ttpApproach,font=\normalsize] at (4.30,4.48)
  {Leading final-approach solution};

\fill[ttpTransition]
  ([yshift=-.5pt]-4.7,3.30) rectangle ([yshift=.5pt]4.7,3.30);
\shade[left color=white,right color=ttpTransition]
  ([yshift=-.5pt]-5.6,3.30) rectangle ([yshift=.5pt]-4.7,3.30);
\shade[left color=ttpTransition,right color=white]
  ([yshift=-.5pt]4.7,3.30) rectangle ([yshift=.5pt]5.6,3.30);
\node[text=ttpTransition,font=\normalsize] at (0,3.66)
  {Transition approximation};

\draw[-{Stealth[length=2.1mm,width=1.4mm]},line width=.8pt]
  (-7.35,2.50)--(7.35,2.50);
\node[anchor=west,font=\normalsize] at (7.52,2.50)
  {$\Delta r=r_p-r_\#$};
\foreach \x/\ticklabel in {
  -5.3/{-1},
  -1.55/{-\Gamma_\star\sqrt{\varepsilon}},
  0/{0},
  1.55/{\Gamma_\star\sqrt{\varepsilon}},
  5.3/{1}}
{
  \draw[line width=.7pt] (\x,2.43)--(\x,2.57);
  \node[anchor=south,font=\normalsize] at (\x,2.62)
    {$\ticklabel$};
}

\shade[left color=white,right color=ttpPlunge!13]
  (-5.3,.10) rectangle (-4.55,2.22);
\fill[ttpPlunge!13] (-4.55,.10) rectangle (-2.30,2.22);
\shade[left color=ttpPlunge!13,right color=white]
  (-2.30,.10) rectangle (-1.55,2.22);
\shade[left color=white,right color=ttpTransition!17]
  (-1.55,.10) rectangle (0,2.22);
\shade[left color=ttpTransition!17,right color=white]
  (0,.10) rectangle (1.55,2.22);
\shade[left color=white,right color=ttpApproach!14]
  (1.55,.10) rectangle (2.30,2.22);
\fill[ttpApproach!14] (2.30,.10) rectangle (4.55,2.22);
\shade[left color=ttpApproach!14,right color=white]
  (4.55,.10) rectangle (5.3,2.22);

\foreach \x in {-5.3,-1.55,1.55,5.3}
  \draw[guide] (\x,.10)--(\x,2.35);
\draw[densely dotted,line width=.4pt,black!35] (0,.10)--(0,2.35);

\node[text=ttpPlunge,font=\normalsize] at (-3.425,1.40)
  {Plunge\\overlap region};
\node[text=ttpPlunge] at (-3.425,.65)
  {$\Gamma_\star\sqrt{\varepsilon}\ll-\Delta r\ll1$};
\node[text=ttpTransition,font=\normalsize] at (0,1.40)
  {Transition\\core};
\node[text=ttpTransition] at (0,.65)
  {$|\Delta r|\lesssim\Gamma_\star\sqrt{\varepsilon}$};
\node[text=ttpApproach,font=\normalsize] at (3.425,1.40)
  {Final-approach\\overlap region};
\node[text=ttpApproach] at (3.425,.65)
  {$\Gamma_\star\sqrt{\varepsilon}\ll\Delta r\ll1$};

\draw[-{Stealth[length=2.1mm,width=1.4mm]},line width=.85pt]
  (7.35,0)--(-7.35,0);
\node[anchor=west,font=\normalsize] at (7.52,0)
  {$\Delta\lambda=\lambda-\lambda_\#$};
\foreach \x/\ticklabel in {
  -5.3/{+\frac{\Gamma_\star}{2}|\log\varepsilon|},
  -1.55/{+\Gamma_\star},
  0/{0},
  1.55/{-\Gamma_\star},
  5.3/{-\frac{\Gamma_\star}{2}|\log\varepsilon|}}
{
  \draw[line width=.8pt] (\x,-.07)--(\x,.07);
  \node[anchor=north,font=\normalsize] at (\x,-.16)
    {$\ticklabel$};
}

\draw[-{Stealth[length=2.1mm,width=1.4mm]},line width=.85pt]
  (2.35,-.88)--(-2.35,-.88);
\node at (0,-1.17) {Inward motion (increasing Mino time)};

\end{tikzpicture}
}
\caption{\justifying Transition domains.
The upper scale shows radial displacement (in units of $M$) relative to the onset of plunge ($r=r_\#$), and the lower scale shows the corresponding Mino time. The inward evolution proceeds from right to left. 
The transition approximation overlaps with the leading final-approach
solution on the right and with the leading plunge solution on the left,
on either side of the transition core. Horizontal spacing is schematic,
and numerical factors of order unity are suppressed.
Fading colors indicate gradual crossover between the domains.}
\label{fig:transition-regions}
\end{figure*}

The combination of radial transition velocity $v_\#$ and local instability timescale $\Gamma_\star$ naturally defines the radial transition interval $|\Delta r|\leq \Delta r_{\rm tran}$, with
\begin{align}\label{Delta r_trans}
\Delta r_{\rm tran} := \Gamma_\star |v_\#| = O(\sqrt\varepsilon).
\end{align}
During this interval the conditions \eqref{transition conditions} apply, and the various approximations used so far (and below) hold. We henceforth refer to this radial interval as the {\it transition core}; see Fig.~\ref{fig:transition-regions}.

To describe the dynamics within the transition core, we write $r_p=r_\#+\Delta r$ in  Eq.~\eqref{preu.u=-1} and then expand in powers of $\Delta r$ at fixed $\varepsilon\ll 1$. Restricting to the core, $|\Delta r|\leq \Delta r_{\rm tran}$, we thus obtain 
\begin{equation}
( \dot{\Delta r})^{2}
 =v_\#^2 + \frac{(\Delta r)^2}{\Gamma_\star^2} +o(\Delta r^2)+o(\varepsilon).
 \label{soldeltaE}
\end{equation}
Crucially, the $O(\Delta r)$ expansion term can be absorbed here in the sub-leading $o(\varepsilon)$ residue, since $\Delta r$ itself satisfies $|\Delta r|\leq \Delta r_{\rm tran}=O(\sqrt{\varepsilon})$, while $r_p^4(E^2-V)$ has a stationary point at $r_\star=r_\#+O(\varepsilon\log\varepsilon)$; thus, the coefficient of the linear expansion term is of $O(\varepsilon\log\varepsilon)$, and the linear term as a whole is $\leq O(\varepsilon^{3/2}\log\varepsilon)$.

With the initial condition $\Delta r(\lambda_\#)=0$, the solution of Eq.\ \eqref{soldeltaE} is
\begin{equation}
 \Delta r_{[0]}(\lambda;\lambda_\#,r_\star)=v_\#\Gamma_\star
 \sinh\!\left(\frac{\Delta\lambda}{\Gamma_\star}\right).
 \label{solr0}
\end{equation}
We use here the subscript $[0]$ to denote the leading-order transition-region solution, as distinguished from the leading-order final-approach solution $r_{\langle 0 \rangle}$ of Eq.~\eqref{HomEQ}. Note how the self-force has fixed the amplitude $v_\# \Gamma_\star$ in this solution through Eq.~\eqref{deltar0sol}. As we shall see below, the time reference $\lambda_\#$ is determined by matching to the final-approach solution.

Since the core transition region is confined to $|\Delta r|\leq \Delta r_{\rm tran}=O(\sqrt{\varepsilon})$, the core solution \eqref{solr0} is restricted to a time interval $\Delta\lambda \sim \Gamma_\star=O(\varepsilon^0)$. However, the laxer conditions  $|\Delta r|\ll1$ and $\dot r_p^{\,2}\ll1$ that define the full transition region are satisfied on an extended domain around the core, with a larger corresponding time interval $|\Delta\lambda|\ll \Gamma_\star|\log \varepsilon|$; see Fig.~\ref{fig:transition-regions}.

In the transition core, the energy-surplus term $v_\#^2$ in Eq.~\eqref{soldeltaE} cannot be neglected relative to the background potential term $(\Delta r)^2/\Gamma_\star^2$, both being of $O(\varepsilon)$. Outside the core, the potential term gradually takes over, until, at $(\Delta r)^2\gg\varepsilon$, the $v_\#^2$ term becomes negligible, and the geodesic approximation based on our reference homoclinic orbits holds. We can therefore identify an {\em overlap region} where both our transition and final approach solutions are together valid, 
\begin{align}
 \sqrt\varepsilon\ll\Delta r\ll1
 \quad\text{(final approach overlap)},
 \label{eq:transition-overlap1}
\end{align}
and another where both our transition and plunge solutions (the latter to be constructed in the next subsection) hold:
\begin{align}
 -1\ll\Delta r\ll-\sqrt\varepsilon
 \quad\text{(plunge overlap)}.
 \label{eq:transition-overlap2}
\end{align}
Figure~\ref{fig:transition-regions} illustrates the various transition domains.

\subsection{Stage 4: Plunge}
\label{sec:plunge}

At the end of the transition,  the inward radial velocity increases gradually, until, at sufficiently negative $\Delta r$, the geodesic potential term $(\Delta r)^2/\Gamma_\star^2$ in Eq.~\eqref{soldeltaE} again becomes dominant. The subsequent motion follows along a near-geodesic plunge trajectory that crosses the event horizon at a finite time $\lambda=\lambda_{\mathcal H}$. As we have seen, the principal orbital parameters (e.g., $E$ and $L$) will have changed only by amounts of $O(\varepsilon\log\varepsilon)$ during the final approach and transition. Hence, at leading order in $\varepsilon$, the plunge trajectory is simply the $r<r_{\star}$ branch of the same geodesic solution that formed the final approach segment.  In other words, it is the branch of the critical geodesic with $E=E_\star^G(r_\star)$ and $L=L_\star^G(r_\star)$ for which $\dot{r}_p<0$ and $r_p(\lambda\to -\infty)=r_\star$. This solution reads
\begin{align}\label{CritEQ}
r_{\{0\}}(\lambda ; \lambda_0,r_\star)&= r_\star - \frac{r_\star}{1 + \frac{p_\star}{4r_\star e_\star} \left(\cosh\left( \frac{\lambda-\lambda_0}{\Gamma_{\star}}\right)-1\right)} ,
\end{align}
where $\lambda_0$ is a new reference time that will be fixed once we match to the transition solution. This plunge geodesic crosses the event horizon at
\begin{equation}
\lambda_{\mathcal H}= \lambda_0- 
 \Gamma_\star\operatorname{arccosh}\!\left(
 1+\frac{4e_\star r_\star r_{\mathcal H}}
          {p_\star(r_\star-r_{\mathcal H})}\right),
 \label{eq:plunge-horizon-offset}
\end{equation}
 where
$r_{\mathcal H}:=1+\sqrt{1-a^2}$ is the horizon radius. Importantly, to ensure $\dot{r}_p<0$ for all $-\infty<\lambda\leq \lambda_{\mathcal H}$, the reference time must be chosen such that
\begin{align}\label{lambda0condition}
\lambda_0>\lambda_{\mathcal H}.
\end{align}
Consequently, in Eq.~\eqref{eq:plunge-horizon-offset} we have selected the negative branch when inverting the $\cosh$ function.

In summary, the leading-order plunge trajectory is described by 
\begin{align}
 E(\lambda;\varepsilon)
 &=E_\star^G(r_\star)
 +O\!\left(\varepsilon\log{\varepsilon}\right),
 \nonumber\\
 L(\lambda;\varepsilon)
 &=L_\star^G(r_\star)
 +O\!\left(\varepsilon\log{\varepsilon}\right),
 \label{eq:plunge-EL-orders} \\
  r_p(\lambda;\varepsilon) 
 &=r_{\{0\}}(\lambda;\lambda_0,r_\star)+o(\varepsilon^0).
 \label{rpPL}
\end{align}
The logarithmically enhanced $O(\varepsilon)$ corrections to $E$ and $L$ are inherited
from the transition evolution in Eq.~\eqref{eq:EL-about-onset}.
To go beyond this leading order description (which we do not endeavor to do here), one would need to retain these terms, determine them by matching to a higher-order transition solution, and also take account of the self-force effect along the plunge.

\section{Composite solution}\label{sec:composite}

We now show how the segments $r_{\langle 0\rangle}(\lambda)$ (final approach), $r_{[0]}(\lambda)$ (transition) and $r_{\{0\}}(\lambda)$ (plunge) can be smoothly combined to form a complete leading-order solution.  We do this in two steps. First, we calibrate the reference times $\lambda_\#$ and $\lambda_0$ so as to ensure that the three solution segments match smoothly in the appropriate asymptotic overlap domains (at leading order in $\varepsilon$). Then we construct a single composite solution that combines the three segments into one in a smooth fashion. 

\subsection{Calibration of reference times}

In the early transition overlap (i.e., for $\Delta\lambda=\lambda-\lambda_\#\ll -1$), the transition solution \eqref{solr0} admits the asymptotic form 
\begin{equation}
 r_{[0]}\simeq r_\# - \frac{1}{2}\Gamma_\star v_\#\, 
 e^{-(\lambda-\lambda_\#)/\Gamma_\star}.
 \label{eq:transition-early}
\end{equation}
In the same overlap region, the final-approach solution of Eq.~\eqref{HomEQ} has the late-time (i.e., $\lambda-\lambda_{\rm ap}\gg 1$) asymptotic form
\begin{equation}
 r_{\langle 0 \rangle}\simeq r_\star +\frac{8e_\star r_\star^2}{p_\star}
 e^{-(\lambda-\lambda_{\rm ap})/\Gamma_\star}.
\end{equation}
Note that the two asymptotic domains indeed overlap, since $\lambda_\#-\lambda_{\rm ap}=O(\log\varepsilon)\gg 1$. Moreover, within this overlap region, we can identify a domain (the early transition overlap) in which $1\gg r_p(\lambda)-r_\star\gg r_\#-r_\star=O(\varepsilon\log\varepsilon)$. In this restricted domain, the second term on the right-hand side of \eqref{eq:transition-early} is much greater than the difference $r_\#-r_\star$, allowing us to replace $r_\#$ with $r_\star$ in that equation, neglecting higher-order terms in $\varepsilon$. Matching the two asymptotic expressions in the restricted overlap domain consequently fixes 
\begin{align}
 \lambda_\#={}&\lambda_{\rm ap}
 +\Gamma_\star\log\!\left(
 \frac{16e_\star r_\star^2}
      {p_\star\Gamma_\star|v_\#|}\right).
 \label{explambdastar}
\end{align}
The velocities also match, with
$\dot{r}_p\simeq-(r_p-r_\star)/\Gamma_\star$ for both $r_p=r_{[0]}$ and $r_p=r_{\langle0\rangle}$.
Recall $v_\#=O(\sqrt{\varepsilon})$, giving $\lambda_\#-\lambda_{\rm ap}=O(\log\varepsilon)$ as expected.

We now turn to the late transition overlap. For $\Delta\lambda\gg 1$, the transition solution \eqref{solr0} admits the asymptotic form 
\begin{equation}
r_{[0]}\simeq r_\star + \frac{1}{2}\Gamma_\star v_\#\, 
 e^{(\lambda-\lambda_\#)/\Gamma_\star}.
 \label{eq:transition-late}
\end{equation}
On the other hand, the plunge solution of Eq.~\eqref{CritEQ} has the early-time ($\lambda-\lambda_0\ll -1$) asymptotic form
\begin{equation}
 r_{\{0\}}\simeq r_\star
 -\frac{8e_\star r_\star^2}{p_\star}
 e^{(\lambda-\lambda_0)/\Gamma_\star}.
\end{equation}
Matching these two asymptotic expressions gives
\begin{align}
 \lambda_0
 &= \lambda_\# +\Gamma_\star\log\!\left(
 \frac{16e_\star r_\star^2}
      {p_\star\Gamma_\star|v_\#|}\right) \nonumber\\
 &=2\lambda_\#-\lambda_{\rm ap} ,
 \label{eq:transition-plunge-time}
\end{align}
up to terms that vanish in the limit $\varepsilon\to 0$. Once again, the corresponding velocities $\dot r_{[0]}$ and $\dot r_{\{0\}}$ also match. Note $\lambda_0-\lambda_\#=O(\log\varepsilon)$.
 
With this, both $\lambda_\#$ and $\lambda_0$ are now fixed in terms of the final apoapsis time $\lambda_{\rm ap}$. The horizon crossing time $\lambda_{\cal H}$ is now also fixed, via Eq.~\eqref{eq:plunge-horizon-offset}.

\subsection{Composite transition-plunge solution}

\begin{figure}[t]
    \centering
    \includegraphics[width=0.99\linewidth]{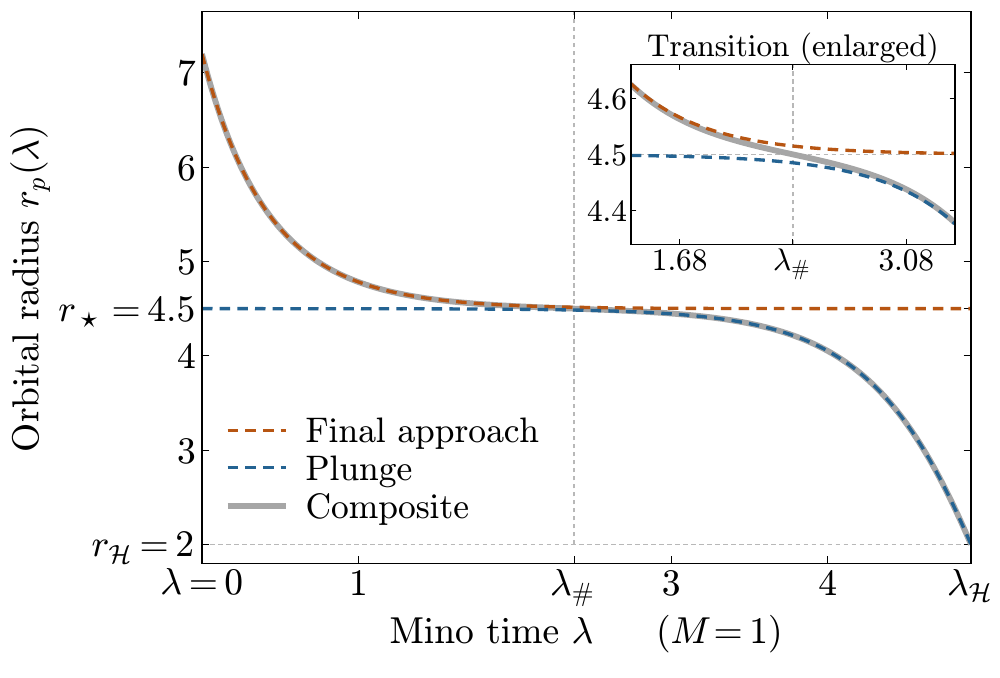}
    \caption{\justifying The composite radial solution \eqref{eq:composite-radius},
    illustrated here for $a=0$, $\varepsilon=10^{-3}$, $e_\star=0.6$
    (giving $p_\star=7.2$ and $r_\star=4.5$), and $\psi_{r\star}=-\pi/2$.
    For this illustration we prescribe a fictitious transition
    velocity $v_\#=-2\sqrt{\varepsilon}$ rather than determining it
    from a self-force calculation. With this choice,
    $\lambda_\#\simeq2.379$, $\lambda_0\simeq5.588$, and
    $\lambda_{\mathcal H}\simeq4.916$.
    The dashed orange curve shows the final approach solution $r_{\langle0\rangle}(\lambda)$, the dashed
    blue curve is the critical plunge solution $r_{\{0\}}(\lambda)$, and the light gray curve is the composite solution $r_{\langle 0 \rangle \{0\}}(\lambda)$. The inset enlarges the transition region.
    Recall that $\lambda=0$ is the separatrix-crossing time.}
    \label{fig:composite}
\end{figure}

With the reference times fixed by Eqs.~\eqref{explambdastar} and \eqref{eq:transition-plunge-time},
the transition expansions of $r_{\langle 0 \rangle}-r_\star$ and
$r_{\{0\}}-r_\star$ supply, respectively, the decaying and
growing exponentials of Eq.~\eqref{solr0}.
Their sum therefore reproduces the leading transition solution in the core.
Subtracting the common constant radius gives the smooth composite solution
\begin{equation}
 r_{\langle 0 \rangle \{0\}}(\lambda):=
 r_{\langle 0 \rangle}(\lambda;r_\star)
 +r_{\{0\}}(\lambda;r_\star)-r_\star,
 \label{eq:composite-radius}
\end{equation}
valid for all $0\leq \lambda\leq \lambda_{\cal H}$. 
This solution agrees with the transition solution in the core transition zone: 
\begin{equation}
 r_{\langle 0 \rangle \{0\}}-r_\#
 =\Delta r_{[0]}
  +o(\sqrt\varepsilon).
\end{equation}
In the final approach ($\lambda\ll \lambda_{\#}$), the plunge contribution $r_{\{0\}}$ in Eq.~\eqref{eq:composite-radius} reduces to $r_\star$, while in the plunge ($\lambda\gg \lambda_{\#}$) it is the approach contribution $r_{\langle0\rangle}$ that does so. Equation~\eqref{eq:composite-radius} thus smoothly interpolates the solution for the radial motion from the separatrix crossing through the transition and down to the horizon, without a need for piecewise matching. An illustrative application of our composite formula is shown in Fig.~\ref{fig:composite}.

\subsection{Matching to the inspiral}

Our composite solution should be attached to the inspiral orbit at $\lambda=0$.
Let $r_{(0)}(\lambda)$ represent the inspiral solution, with $r_{(0)}(0)$
its value at the inspiral endpoint, where the separatrix is crossed. For the inspiral to match continuously to the final approach segment, we need $r_{(0)}(0)=r_p^\star$ exactly. However, our composite solution satisfies $r_{\langle 0 \rangle\{0\}}(0)=r_p^\star$ only up to $O(\varepsilon)$ corrections, since $r_{\{0\}}-r_\star$ fails to vanish exactly at $\lambda=0$, leaving a nonzero $O(\varepsilon)$ residue there: a direct calculation, using Eqs.~\eqref{CritEQ} and \eqref{eq:transition-plunge-time}, yields
\begin{align}
r_{\langle0\rangle\{0\}}(0)
={}&r_p^\star
-
\frac{p_\star\Gamma_\star^2v_\#^2}
     {32e_\star r_\star^2}
e^{-\lambda_{\rm ap}/\Gamma_\star}+O(\varepsilon^2), 
\end{align}
where we recall $v^2_\#=O(\varepsilon)$. 
The existence of this $O(\varepsilon)$ mismatch is not surprising, since in our leading-order analysis we do not control $O(\varepsilon)$ terms of the solution in the approach (or plunge) segments. 

As a practical mitigation, the mismatch can be removed with a simple ad-hoc $O(\varepsilon)$ calibration of our composite solution, without affecting the validity of the solution at leading order. Specifically, we introduce the overall inspiral-transition-plunge composite $r_{(0)\langle0\rangle\{0\}}(\lambda)$, defined piecewise through
\begin{align}\label{eq:inspiral-composite-radius0}
    r_{(0)\langle0\rangle\{0\}}(\lambda<0)=r_{(0)}(\lambda) ,
\end{align}
and 
\begin{align}
&r_{(0)\langle0\rangle\{0\}}(0\leq\lambda\leq\lambda_{\mathcal H})
= \nonumber \\
&\qquad r_{\mathcal H}
+\frac{r_{(0)}(0)-r_{\mathcal H}}
       {r_{\langle0\rangle\{0\}}(0)-r_{\mathcal H}}
\bigl[r_{\langle0\rangle\{0\}}(\lambda)-r_{\mathcal H}\bigr].
\label{eq:inspiral-composite-radius}
\end{align}
This prescription ensures
$r_{(0)\langle0\rangle\{0\}}(0)=r_{(0)}(0)$ exactly,
as well as preserving $r_{(0)\langle0\rangle\{0\}}(\lambda_{\mathcal H})
=r_{\mathcal H}$; and it coincides with the transition composite $r_{\langle0\rangle\{0\}}(\lambda)$ on $0\leq\lambda\leq\lambda_{\mathcal H}$ at leading order in $\varepsilon$, as required. 
We stress that the $O(\varepsilon)$ correction that Eq.~\eqref{eq:inspiral-composite-radius} assigns to $r_{\langle0\rangle\{0\}}$ is an ad-hoc adjustment that ensures a continuous matching to the inspiral solution, and not a physical subleading correction to our leading-order solution. 

Equations \eqref{eq:inspiral-composite-radius0} and \eqref{eq:inspiral-composite-radius} constitute our final composite model for the radial motion. It is continuous everywhere, but we note that the radial velocity $\dot r_{(0)\langle0\rangle\{0\}}$ suffers a small discontinuity [of $O(\varepsilon)$] at $\lambda=0$, the point of separatrix crossing. This remaining discontinuity could also be removed, if needed in practice, through a further $O(\varepsilon)$ refinement in Eq.~\eqref{eq:inspiral-composite-radius}.

\section{Energy excess $\Delta_\#$ in a scalar-field toy model}
\label{sec:scalar}

The self-force information required as input for our composite transition model is fully encapsulated in the single quantity $v_\#$---the radial transition velocity---or, equivalently, in the energy excess parameter $\Delta_\#$ defined in Eq.~\eqref{DeltaStar} [the relation between $v_\#$ and $\Delta_\#$ is given in Eq.~\eqref{deltar0sol}]. In general, to obtain $\Delta_\#$ requires an integration of the local gravitational self-force along the homoclinic geodesic segment that forms the final approach trajectory. Unfortunately, at the current time there exist no gravitational self-force codes with such capability. In Sec.~\ref{sec:waveforms} we will sidestep this limitation by focusing on the specific case where the separatrix crossing occurs just after the last periastron passage, a whole radial period prior to the transition, a case in which the relevant self-force data can instead be obtained through a balance law from the asymptotic fluxes of energy and angular momentum, which are more easily computed.

An important question is whether the excess energy $\Delta_\#$ is necessarily positive at the end of the final approach, so that a transition to plunge follows immediately under all circumstances. In our development so far we have {\it assumed} $\Delta_\#>0$ for all $r_\star,\psi_{r\star}$. Our numerical calculations in Sec.~\ref{sec:waveforms} will confirm this assumption for a broad range of $r_\star$ values in the case of separatrix crossing right after periastron (small positive crossing phase $\psi_{r\star}$). A question remains, whether the assumption holds for other values of $\psi_{r\star}$. A compounding aspect is that {\it a priori} one expects the value of $\Delta_\#$ to depend on the perturbative gauge in which the self-force is expressed. 

In this section we will examine the assumption $\Delta_\#>0$ in a scalar-field toy model, where the smaller object is replaced with a pointlike scalar charge, and instead of the gravitational self-force one considers the back-reaction force from the scalar field sourced by the charge. In this framework there do exist suitable codes for calculating the local self-force, and hence also the (scalar-field analog of) $\Delta_\#$, for any $\psi_{r\star}$ value, at least in the Schwarzschild case $a=0$. No gauge ambiguity afflicts the results in this model. An obvious caveat is that our results do not necessarily carry over to the gravitational case. Instead, one should regard them as suggestive.

\subsection{Scalar-field toy model}
\label{Sec:scalar}

Our toy model consists of a particle carrying a scalar charge $Q\ll \sqrt{m_p M}$ in orbit around a Schwarzschild black hole. We define the small parameter 
\begin{align}
  \varepsilon_\text{s} := \frac{Q^2}{m_p M}  ,
\end{align}
which is the analog of the small mass ratio in the purely gravitational case. The scalar charge sources a scalar field $\Phi\propto Q$, which we take to be massless, minimally coupled, and governed by the Klein-Gordon equation on the Schwarzschild background,
\begin{equation}
\nabla^\alpha\nabla_\alpha \Phi = -4\pi Q \int_{-\infty}^{\infty} \frac{\delta^4(x-x_p(\tau))}{\sqrt{-\bar g(x)}}d\tau.
\label{eqn:Scalar3+1}
\end{equation}
Here $\bar g$ denotes the determinant of the Schwarzschild metric (evaluated on the equatorial plane). The scalar field's back-reaction produces a self-force on the particle, proportional to $Q^2$. The equations of motion are again given by (\ref{EOM}), but replacing the gravitational self-force $m_p F_{\beta}$ with the scalar-field self-force, given by
\begin{equation}\label{eom_scalar}
Q(\delta_{\beta}^{\alpha}+u^\alpha u_\beta)\nabla_\alpha \Phi^R =: m_p F^{(\Phi)}_\beta,
\end{equation}
where $\Phi^R$ denotes the Detweiler-Whiting regular part of the scalar field $\Phi$ \cite{Detweiler:2002mi}, evaluated at the location of the particle. In this model we ignore the gravitational self-force.

\subsection{Implementation}

In order to calculate the scalar-field self-force on the homoclinic orbit, we adapt a code written by two of us (LB and OL) originally designed to solve for the scalar field on scattering geodesics \cite{Barack:2022pde}. For a given geodesic, this code solves a 1+1-dimensional spherical-harmonic decomposition of Eq.~(\ref{eqn:Scalar3+1}) for the time-radial modes of the scalar field $\Phi$. Standard mode-sum regularization \cite{Barack:1999wf,Barack:2000eh} is then used to construct the scalar-field self-force components $F_\alpha^{(\Phi)}$. We refer the reader to Ref.~\cite{Barack:2022pde} for a detailed description of the numerical method. The version of the code used here contains several improvements and adaptations relative to the original method of Ref.~\cite{Barack:2022pde}, as follows. (i) The finite-difference scheme has had higher-order corrections added, bringing it to global cubic convergence with resolution; (ii) the geodesic solver was modified to be able to handle homoclinic orbits; and (iii) the orbit's start and end conditions were adjusted for the homoclinic case, such that each run simulates a user-specified number of azimuthal periods, with an equal number of cycles occurring before and after apoapsis. The full details of the updated code will be released in a forthcoming publication.

\subsection{Results}
 
Using the adapted code, we obtained the self-force along the homoclinic orbits for a sample of eccentricities in the range $0.1 \leq e_\star\leq 0.98$. From (the scalar-field version of) Eqs.~\eqref{EOM}, we then obtained the rates of change of energy and angular momentum, $\dot E$ and $\dot L$, and used these to construct the combination $\dot E - \Omega_\star \dot L$, whose time integral, from separatrix crossing at $\lambda=0$, is the quantity $\Delta_\#$ of interest:
\begin{align}
    \Delta_\# := \lim_{\varepsilon_\text{s} \to 0}\, \varepsilon_\text{s}^{-1}\int_{0}^\infty (\dot E - \Omega_\star \dot L)d\lambda,
\end{align}
recalling Eq.~(\ref{DeltaStar}) with Eq.~(\ref{def:Delta E and L}).

\begin{figure}
    \centering
    \includegraphics[width=\linewidth]{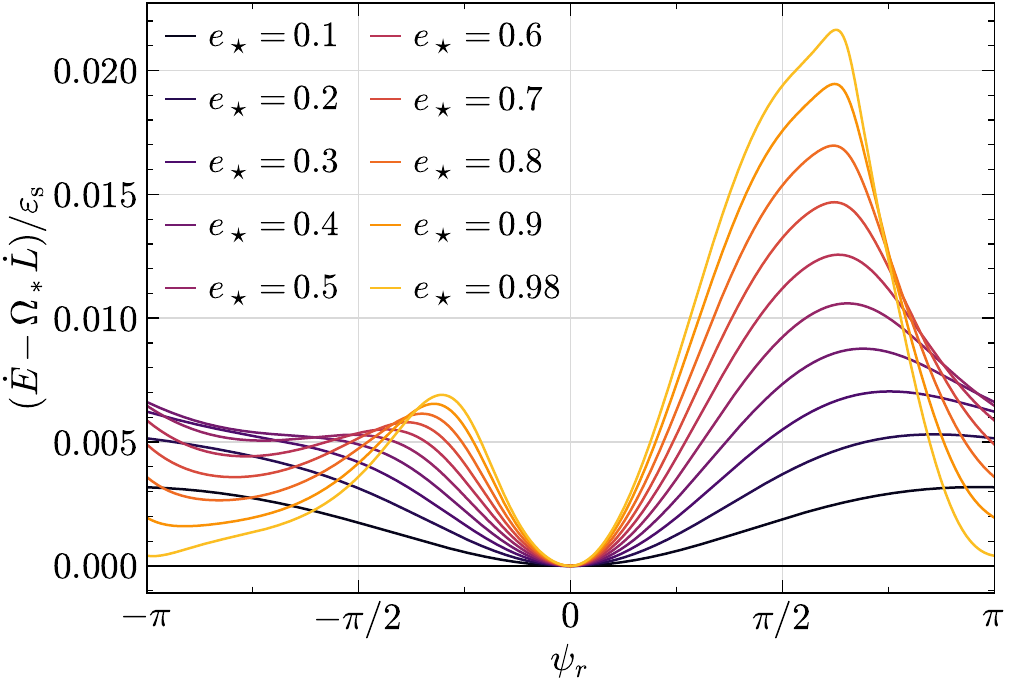}
    \caption{\justifying
    The combination $\dot E - \Omega_\star \dot L$, whose $\lambda$ integral is the energy excess $\Delta_\#$, plotted against the radial phase $\psi_{r}(\lambda)$ along the homoclinic orbit, for a variety of eccentricities in the scalar-field toy model. The positivity of this integrand implies that the integral $\Delta_\#$ is positive for any initial phase  $\psi_{r\star}$. Recall $\psi_r=0$ corresponds to periapsis.
    }
    \label{fig:ScalarDeltaStarIntegrand}
\end{figure}

Figure \ref{fig:ScalarDeltaStarIntegrand} shows the integrand $\dot E - \Omega_\star \dot L$ as a function of the radial phase $\psi_r$ along the homoclinic orbit. We can see that for all eccentricities in our sample, the integrand is positive everywhere along the orbit. This implies $\Delta_\#>0$ for any crossing phase $\psi_{r\star}=\psi_r(\lambda=0)$, which in turn means that after separatrix crossing the orbit transits to plunge immediately, within less than a radial period. This, as applied to the gravitational case, is our working assumption in this paper.

\begin{figure}
    \centering
    \includegraphics[width=\linewidth]{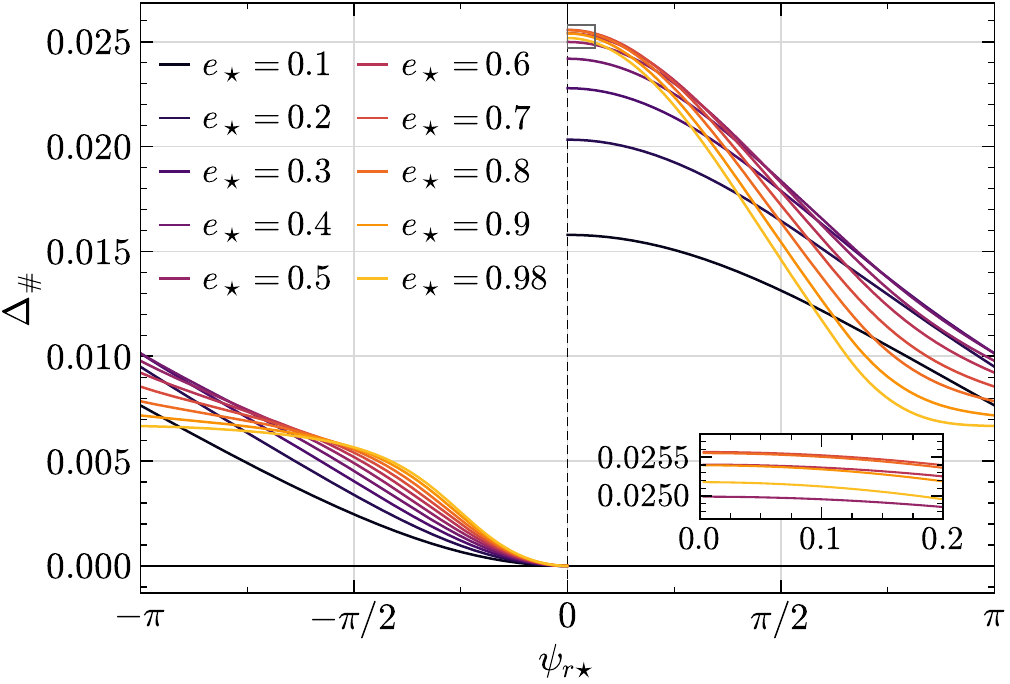}
    \caption{\justifying
    Energy excess at transition, $\Delta_\#$, as a function of the crossing phase $\psi_{r\star}$, 
    for a variety of eccentricities in the scalar-field toy model. The inset expands the region marked by a box in the main frame.  The energy excess is discontinuous at $\psi_{r\star}=0$, which separates between the scenario where crossing the separatrix at periastron is followed immediately by a transition to plunge and the case where the particle escapes outwards for one additional radial cycle. No such discontinuity occurs for separatrix crossing around the last apastron at $\psi_{r\star}=\pm\pi$.}
    \label{fig:ScalarDeltaStar2}
\end{figure}

\begin{figure}
    \centering
    \includegraphics[width=\linewidth]{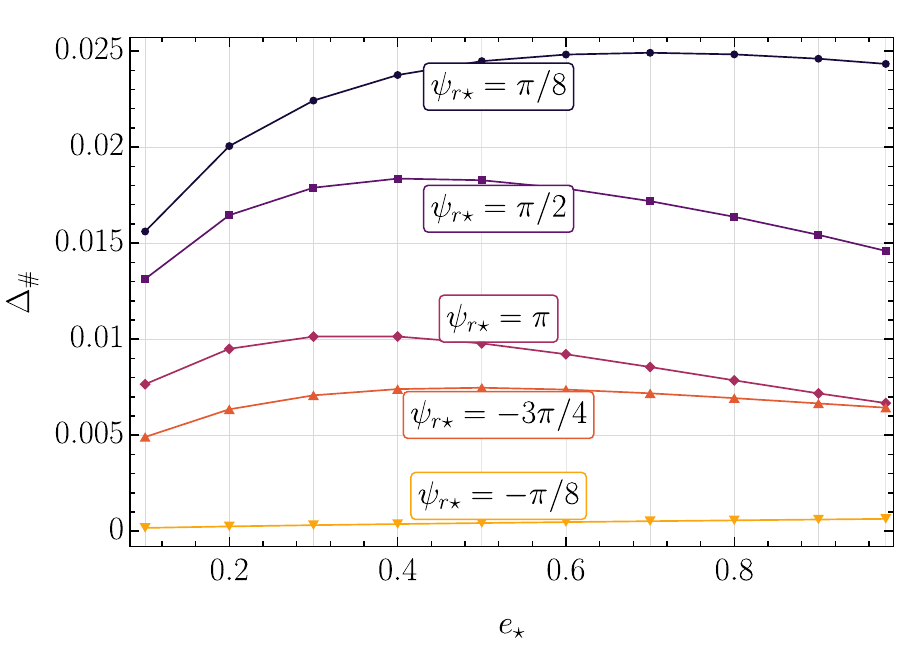}
    \caption{\justifying Energy excess at the transition, $\Delta_{\#}$, computed within the scalar-field model, as a function of $e_\star$, for several fixed values of crossing phase $\psi_{r\star}$. Interestingly, the energy excess appears to peak at certain ($\psi_{r\star}$-dependent) values of the eccentricity, except at small negative values of $\psi_{r\star}$ (i.e., short final approach trajectories).}
    \label{fig:Delta vs e scalar}
\end{figure}

In Fig.~\ref{fig:ScalarDeltaStar2} we show the integrated energy excess $\Delta_\#$ itself,  
for the same eccentricities, as a function of the crossing phase $\psi_{r\star}$. 
The nearer to the last pericenter the separatrix crossing occurs, the larger the energy excess is at the transition to plunge. In other words, at any given value of the eccentricity, $\Delta_\#$ is maximal for $\psi_{r\star}\to 0^+$, i.e.~when the separatrix is crossed immediately after a periastron passage. 
Interestingly, our data suggest that the overall maximum value of $\Delta_\# $ is attained at an eccentricity of around $e_\star\sim 0.7$, with values dropping a little at higher eccentricities. This nonmonotonicity in $e_\star$ is further highlighted by the results in Fig.\ \ref{fig:Delta vs e scalar}, where we plot $\Delta_\#$ as a function of $e_\star$ for a variety of constant crossing-phase values $\psi_{r\star}$.

\begin{figure}
    \centering
    \includegraphics[width=0.95\linewidth]{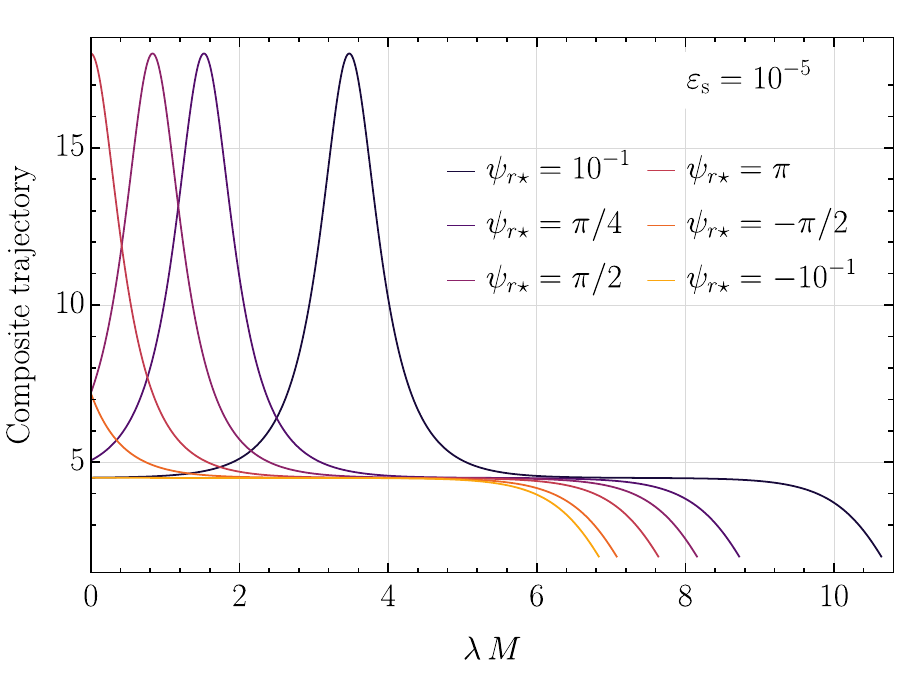}
    \caption{\justifying Composite radial solutions $r_{(0)\langle 0 \rangle \{0\}}(\lambda)$ in the scalar-field toy model. Here we fix $\varepsilon_\text{s}= 10^{-5}$ and $e_\star=0.6$ (corresponding to $r_\star = 4.5$ and $r_{\rm ap} = 18$), and consider systems with different crossing phases $\psi_{r\star}$. Mino time $\lambda$ is measured from the separatrix crossing time at $\lambda=0$.}
\label{fig:trajectories_many_psi}
    \label{fig:MR traj many psi scalar}
\end{figure}

Given $\Delta_\#$, the transition velocity $v_\#$ is obtained using \eqref{deltar0sol}, and subsequently one can determine the reference times $\lambda_{\rm ap}$, $\lambda_\#$ and $\lambda_0$ using Eqs.~(\ref{eq:lambda apoapsis}), (\ref{explambdastar}) and (\ref{eq:transition-plunge-time}). This fixes the final approach solution $r_{\langle0\rangle}(\lambda)$ and the plunge solution $r_{\{0\}}(\lambda)$, and hence also the composite solutions $r_{\langle 0 \rangle \{0\}}(\lambda)$ in Eq. \eqref{eq:composite-radius} and $r_{(0)\langle0\rangle\{0\}}$ in Eq. (\ref{eq:inspiral-composite-radius}). 
In Fig.~\ref{fig:MR traj many psi scalar} we show the composite radial trajectory $r_{(0)\langle0\rangle\{0\}}(\lambda)$ for $\varepsilon_\text{s}= 10^{-5}$, $e_\star=0.6$ and a variety of crossing phases $\psi_{r\star}$. All orbits shown cross the separatrix at the same instance, $\lambda=0$, but their future evolution depends sensitively  on $\psi_{r\star}$, mirroring the behavior first highlighted in \cite{Becker:2024xdi,Becker:2025zzw}. 

\begin{figure}
    \centering
    \includegraphics[width=0.95\linewidth]{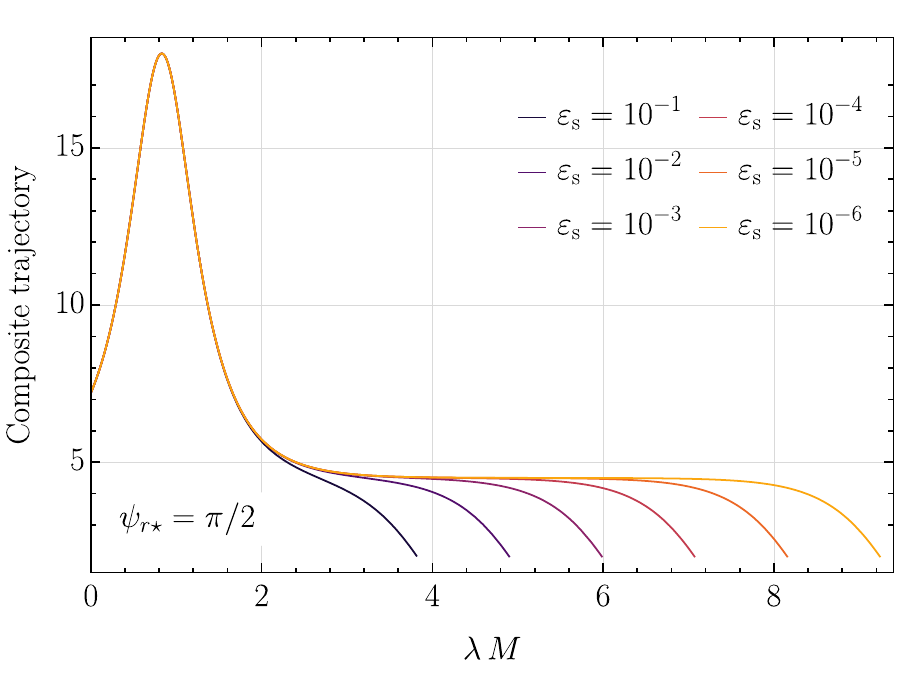}
    \caption{\justifying Composite radial trajectories $r_{(0) \left< 0 \right> \{0\}}(\lambda)$ in the scalar-field model for $e_\star = 0.6$, $\psi_{r\star} = \pi/2$ and several values of $\varepsilon_\text{s}$. }
    \label{fig:MR traj many eps scalar}
\end{figure}

\begin{figure}
    \centering
    \includegraphics[width=0.95\linewidth]{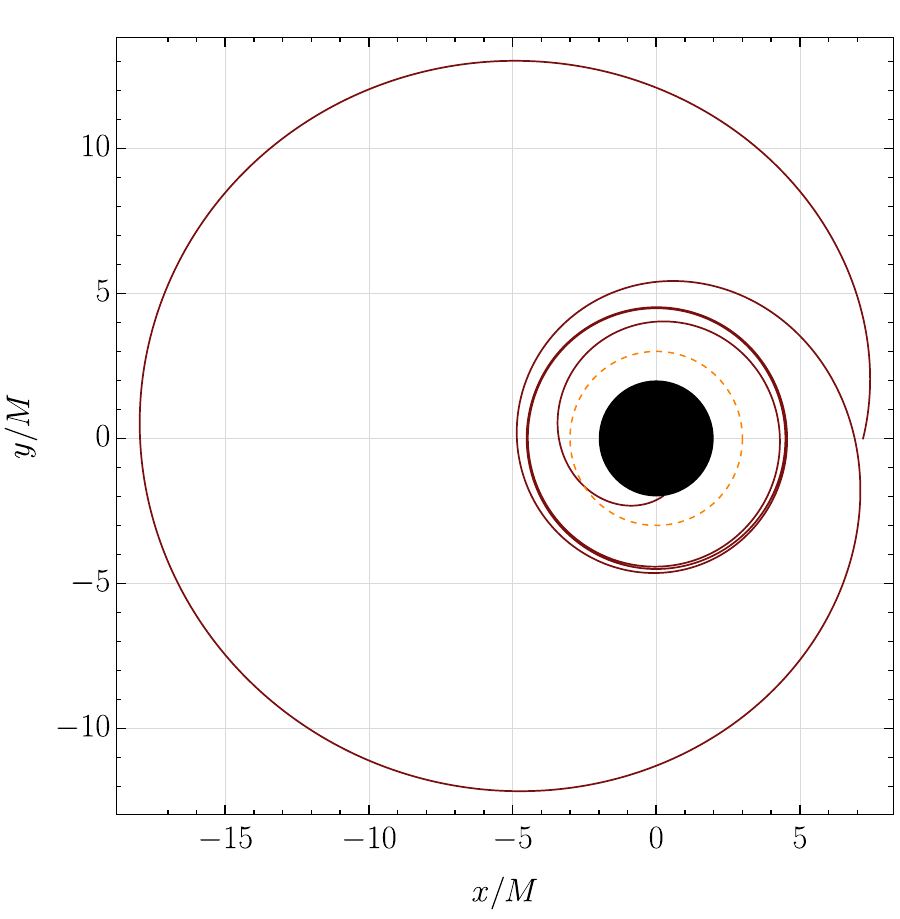}
    \caption{\justifying Composite transition-plunge trajectory in the orbital plane, computed in the scalar-field model for $\varepsilon_\text{s} = 10^{-5}$, $e_\star = 0.6$ and $\psi_{r\star} = \pi/2$.
The reference unstable circular orbit in this case has a radius $r_\star = 4.5\,M$.
The black disk marks the primary black hole and the dashed circle indicates the light ring at $r = 3M$. The projection onto the orbital plane uses $x=r\cos\varphi$ and $y=r\sin\varphi$, where $r,\varphi$ are Schwarzschild coordinates. The start point of the displayed orbital segment is the separatrix crossing.}
    \label{fig:scalar traj in xy}
\end{figure}

In Fig.~\ref{fig:MR traj many eps scalar} we display the radial trajectories for a fixed value of the crossing phase ($\psi_{r\star} = \frac{\pi}{2}$), this time varying over $\varepsilon_\text{s}$. As expected, the transition lasts longer with decreasing $\varepsilon_\text{s}$. A sample orbital trajectory in the equatorial plane is shown in Fig.~\ref{fig:scalar traj in xy} for $\varepsilon_\text{s} = 10^{-5}$, $e_\star=0.6$ and $\psi_{r\star} = \pi/2$.

\begin{figure}
    \centering
    \includegraphics[width=0.95\linewidth]{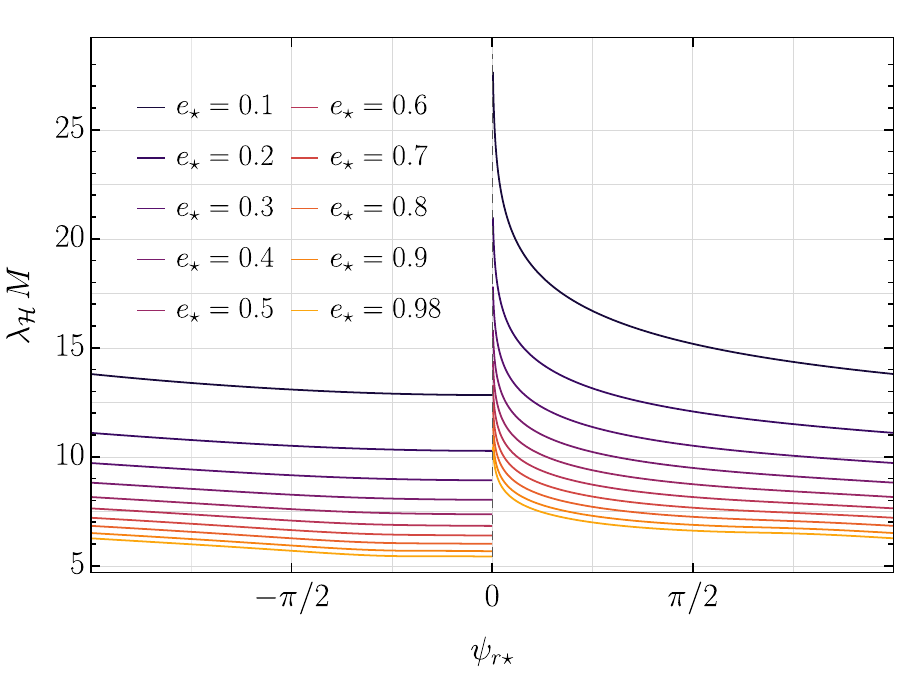}
    \caption{\justifying Horizon crossing time $\lambda_{\mathcal{H}}$, measured from the separatrix crossing at $\lambda=0$, as a function of the crossing phase $\psi_{r\star}$, for $\varepsilon_\text{s} = 10^{-5}$ and several fixed values of the eccentricity $e_\star$ in the scalar-field model. $\psi_{r\star}=0^+$ corresponds to separatrix crossing immediately after the last periastron passage, while $\psi_{r\star}=0^-$ corresponds to crossing immediately before it. Note the discontinuity in $\lambda_{\mathcal{H}}$ at $\psi_{r\star} = 0$. }
    \label{fig:lambdaH scalar}
\end{figure}

Perhaps the most striking aspect of the transition dynamics is the evident discontinuity at $\psi_{r\star}=0$.  A concrete example is shown in Fig.~\ref{fig:lambdaH scalar}, where we plot the horizon crossing time $\lambda_{\cal H}$ (measured from separatrix crossing), as obtained from Eq.~\eqref{eq:plunge-horizon-offset}, as a function of the crossing phase $\psi_{r\star}$, with all other parameters held fixed. Recall that for $\psi_{r\star}\to 0^+$ the object executes a further complete radial cycle before transiting to plunge, while for $\psi_{r\star}\to 0^-$ the crossing of the separatrix just before periastron proceeds immediately with a transition to plunge without a further radial excursion. This produces a discontinuity in the transition time (as measured here by the time interval from separatrix crossing to the horizon) at $\psi_{r\star}=0$. This is a genuine discontinuity (and not an artifact of any of our various approximations or of the point-particle idealization). It is fundamentally attributed to the nature of the separatrix as a critical curve in parameter space even at finite $\varepsilon$.  A similar discontinuity will be manifest in the purely gravitational problem too.

In reference to Fig.~\ref{fig:lambdaH scalar}, we remark that we have excluded from the plot a small region $|\psi_{r\star}|\leq \sqrt{\varepsilon_\text{s}}$ around the periastron, where (recall our discussion at the end of Sec.~\ref{sec:stage1}) our current transition model is not expected to hold: indeed, a naive extension of our composite model to $\psi_{r\star}=0$, on either side, gives a divergent transition time, manifestly nonphysical. In Sec.~\ref{sec:conclusion} we will discuss this failure and suggest possible remedies. 

\section{Composite gravitational waveforms}
\label{sec:waveforms}

We now return to the purely gravitational problem, again restricting to a nonspinning primary for our implementation here. Since at present we have no way of calculating the gravitational self-force along the homoclinic final-approach trajectory, we restrict to the special case $\psi_{r\star}\to 0^+$, i.e.~when the separatrix is crossed immediately after the last periapsis passage. In this case, the self-force integrals needed for calculating the energy excess $\Delta_\#$ can be deduced from asymptotic gravitational-wave flux calculations, for which we do have a method.  This method, which is based on a numerical integration of the Regge-Wheeler-Zerilli (RWZ) perturbation equations with a homoclinic source, is developed and presented in detail in an accompanying paper \cite{TE_Paper2}, hereafter referred to as Paper II. Here we will give a brief review of the calculation method, present numerical results for the energy excess 
\begin{align}
    \Delta_\#(0^+):=\Delta_\#(\psi_{r\star}\to 0^+)
\end{align}
(as a function on the 1-parameter space of homoclinic geodesics), and display a sample of resulting composite transition solutions and corresponding gravitational waveforms. 

A complication that arises is that, as mentioned above, our current composite model does not apply for $|\psi_{r\star}|\lesssim \sqrt\varepsilon$, so we are not currently able to directly probe the special case $\psi_{r\star}\to 0^+$. As a practical workaround, we will instead consider here a small but nonvanishing crossing phase, specifically taking $\psi_{r\star}=\sqrt{\varepsilon}$.  We then make use of the fact that $\Delta_{\#} (\sqrt{\varepsilon})= \Delta_{\#}(0^+) +O(\varepsilon)$, i.e., within our leading-order treatment it does not matter if one calculates the energy excess by integrating from $\psi_{r\star}=0^+$ or from $\psi_{r\star}=\sqrt{\varepsilon}$. To see this, consider 
\begin{align}\label{diff}
    \Delta_\#(0^+)-\Delta_\#(\sqrt{\varepsilon})=\varepsilon^{-1}\int_{r_\star}^{r^\star_p}(\dot{E}-\Omega_\star \dot{L})dr_p/\dot{r}_p,
\end{align}
with $r_p^\star=p_\star/(1+e_\star\cos\sqrt{\varepsilon})$.
Recalling Eq.~\eqref{F.u=0} (as applied near the circular orbit with radius $r_\star$ at leading order in $r_p-r_\star$), we find $(\dot{E}-\Omega_\star \dot{L})/\dot{r}_p=\accentset{\circ}{F}_r/u^t +O(\varepsilon)=O(\varepsilon)$. Since the integration interval is $r^\star_p-r_\star=O(\varepsilon)$, we find that the difference in Eq.~\eqref{diff} is indeed of $O(\varepsilon)$ and hence subdominant. The conclusion is that $\Delta_\#(\sqrt{\varepsilon})$ is well approximated by the invariant energy excess $\Delta_\#(0^+)$, which, as explained, can be obtained from a flux calculation.

\subsection{Calculation of $\Delta_\#(0^+)$}
\label{subsec:fluxes}

In Paper II a method is developed for calculating the RWZ even and odd-parity modal functions $\Psi_{\ell m}^{\rm e/o}(t,r)$, sourced by a homoclinic orbit or by a critical plunging orbit, together with a frequency-domain numerical implementation code. 
The key complication is the subtle distributional nature of the Fourier spectrum in this case; Paper II explains the issue and shows how it can be handled in practice. From the frequency-domain solutions we reconstruct the time-domain modal functions $\Psi_{\ell m}^{\rm e/o}(t,r)$ following the conventions of \cite{Martel:2005ir}, from which, in turn, the asymptotic fluxes of energy and angular momentum at future null infinity and through the future event horizon are readily computed using standard integral formulas (as in, e.g., \cite{Thorne:1980ru, Martel:2005ir,Forseth:2015oua,Munna:2020iju}). In our case, specifically, we construct the instantaneous rates
\begin{align}
\dot{\mathcal{E}}^+(u(\lambda))&:=  \lim_{v\to\infty}\frac{1}{64\pi}\sum_{\ell m}\sum_\text{e/o} \alpha_\ell \, \left|\partial_u \Psi^{\text{e/o}}_{\ell m}\right|^2,
\nonumber \\   \label{flux}
\dot{\mathcal{L}}^+(u(\lambda))&:=  \lim_{v\to\infty}\frac{1}{64\pi}\sum_{\ell m} \sum_\text{e/o}\alpha_\ell\, \text{Re} \left[ i m \overline{\Psi^{\text{e/o}}_{\ell m}}\partial_u \Psi^{\text{e/o}}_{\ell m}\right],  
\end{align}
where $u=t-r^*$ and $v=t+r^*$ are standard Eddington-Finkelstein null coordinates [with $r^*$ being the Schwarzschild tortoise coordinate, satisfying $dr^*/dr=1/f(r)$], $\alpha_\ell:=(\ell+2)!/(\ell-2)!$, and the limit evaluates the quantities at null infinity, as functions of retarded time $u$. We then associate each value of $u$ with a corresponding value of $\lambda$ on the homoclinic worldline using the retardation rule $u(\lambda)=t_p(\lambda)-R$, with the time shift $R$ fixed by a condition $u(0)=0$. With this, the quantities $\dot{\mathcal{E}}^+$ and $\dot{\mathcal{L}}^+$ are now considered functions along the orbit. We similarly construct the quantities $\dot{\mathcal{E}}^-$ and $\dot{\mathcal{L}}^-$ associated with energy and angular momentum flowing down the event horizon, using the same expression as in \eqref{flux} with the replacement $u\leftrightarrow v$. These too are then considered functions along the homoclinic worldline, this time using the rule $v(\lambda)=t_p(\lambda)+R$. The totals $\dot{\mathcal{E}}=\dot{\mathcal{E}}^++\dot{\mathcal{E}}^-$ and $\dot{\mathcal{L}}=\dot{\mathcal{L}}^++\dot{\mathcal{L}}^-$ are then obtained, acting as proxies for the local rates $-\dot{E}$ and $-\dot{L}$. Using these, we finally calculate 
\begin{align}
    \Delta_\#(0^+) = \lim_{\varepsilon\to 0}\varepsilon^{-1}\int_{-\infty}^\infty (\Omega_\star \dot{\cal L}-\dot {\cal E})d\lambda
\end{align}
for a sample of fixed homoclinic geodesics, parametrized by $e_\star$ (or, equivalently, by $r_\star$).


\begin{table}
    \centering
    \begin{tabular}{ccc}
        \hline\hline
        $e_\star$ & $\Delta_\#(0^+)$ & $v_\#/\sqrt{\varepsilon}$ \\
        \hline
        $0.1$ & $0.05364$ & $-10.11$ \\
        $0.2$ & $0.06540$ & $-10.00$ \\
        $0.3$ & $0.07128$ & $-9.473$ \\
        $0.4$ & $0.07556$ & $-8.945$ \\
        $0.5$ & $0.07987$ & $-8.511$ \\
        $0.6$ & $0.08497$ & $-8.189$ \\
        $0.7$ & $0.09129$ & $-7.972$ \\
        $0.8$ & $0.09892$ & $-7.843$ \\
        $0.9$ & $0.1086$  & $-7.808$ \\
        \hline\hline
    \end{tabular}
    \caption{Numerical values for the specific energy excess $\Delta_\#(0^+)$ and normalized transition velocity $v_\#/\sqrt{\varepsilon}$, for a sample of eccentricities $e_\star$.}
    \label{tab:delta and v vs eccentricity}
\end{table}

Paper II describes a range of validation checks that have been carried out to establish confidence in our computed values of $\dot{\mathcal{E}}^\pm$ and $\dot{\mathcal{L}}^\pm$. These include (i) confirmation that the sums over $\ell$ in Eqs.~(\ref{flux}) converge exponentially in the two asymptotic domains, as expected; and (ii) tests against the flux values tabulated in Ref.~\cite{Gundlach:2012aj} for unstable circular geodesics, noting that the {\em average} rates $\dot{\mathcal{E}}^\pm$ and $\dot{\mathcal{L}}^\pm$ along the homoclinic orbit are dominated by the circular-orbit contributions \cite{Barack:2026izc}.

\begin{figure}
    \centering
    \includegraphics[width=0.995\linewidth]{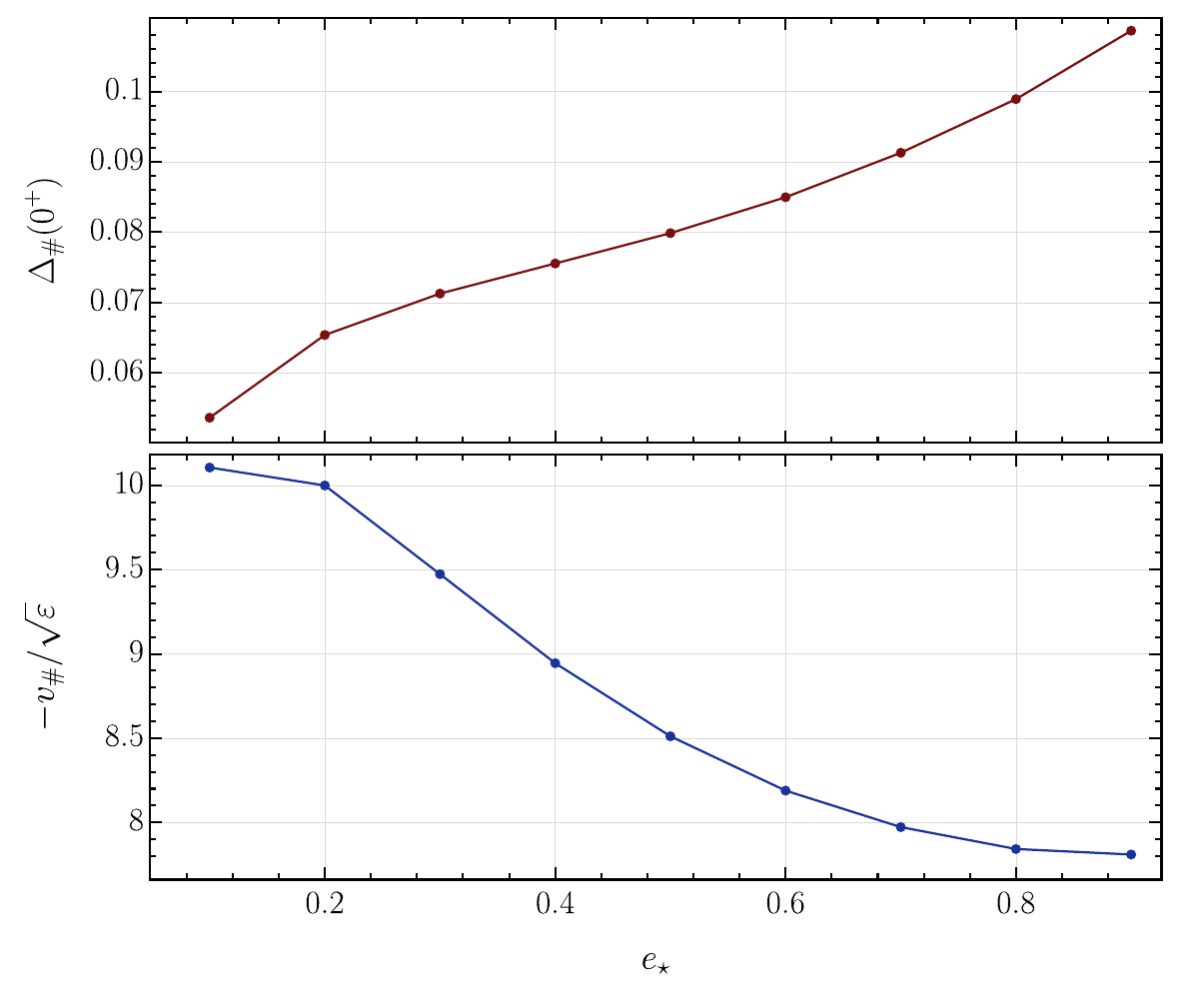}
    \caption{\justifying Top panel: specific energy excess $\Delta_\#(0^+)$ for different eccentricities $e_\star$. The numerical values used for this plot are shown in Table \ref{tab:delta and v vs eccentricity}. Bottom panel: corresponding values of the inward radial transition velocity $v_\#$ (normalized by $\sqrt{\varepsilon}$).}
    \label{fig:Delta}
\end{figure}

Our numerical results for $\Delta_\#(0^+)$ are displayed in Table \ref{tab:delta and v vs eccentricity} and Fig.~\ref{fig:Delta}. We find $\Delta_\#(0^+)>0$ for all $e_\star$ values in our sample, suggesting that a separatrix crossing at very small $\psi_{r\star}>0$ is always followed by a transition to plunge one radial period later, as assumed in our formulation. We note that the energy excess in the purely gravitational problem appears to increase monotonically with the eccentricity (at least in the range $0.1\leq e_\star\leq 0.9$), unlike in our scalar-field model. However, the magnitude of the inward radial transition velocity, $|v_\#|$, appears to {\em decrease} monotonically with $e_\star$. 

\subsection{Composite orbits and waveforms}
\label{sec:composite-waveforms}
\label{sec:model}

Once the energy excess $\Delta_\#(0^+)$ has been computed for a system with particular values of $\varepsilon$ and $e_\star$, the composite radial solution $r_p(\lambda)=r_{(0)\langle0\rangle\{0\}}(\lambda)$ can be constructed using Eq.~\eqref{eq:inspiral-composite-radius}, where in our case we set the crossing phase at $\psi_{r\star}=\sqrt{\varepsilon}$ as discussed, with the corresponding end-of-inspiral radius $r_{(0)}=r^\star_p$ computed from Eq.~\eqref{rpsir}. The azimuthal motion is then obtained, at the appropriate level of approximation, via the Schwarzschild geodesic relation $\dot \varphi_p(\lambda)=L^G_\star(r_\star)$. With this, we have at hand a complete description of the orbit from the end of inspiral through to the transition and final plunge.  

The above solutions $r_p(\lambda)$ and $\varphi_p(\lambda)$ are then used to construct the energy-momentum sourcing function for the RWZ equations, as detailed in Paper II. 
We build the homoclinic and critical-plunge waveforms using our RWZ waveform solver code and assemble them after alignment into a composite waveform, as also detailed therein. Finally, from the RWZ master-function solutions $\Psi_{\ell m}^{\rm e/o}$ we construct the gravitational waveform polarizations $h_{\ell m}^{+/\times}$ for individual $\ell m$ modes at null infinity. 

\begin{center}
\begin{figure*}
    \centering
    \begin{subfigure}{0.49\textwidth}
        \centering
        \includegraphics[width=\linewidth]{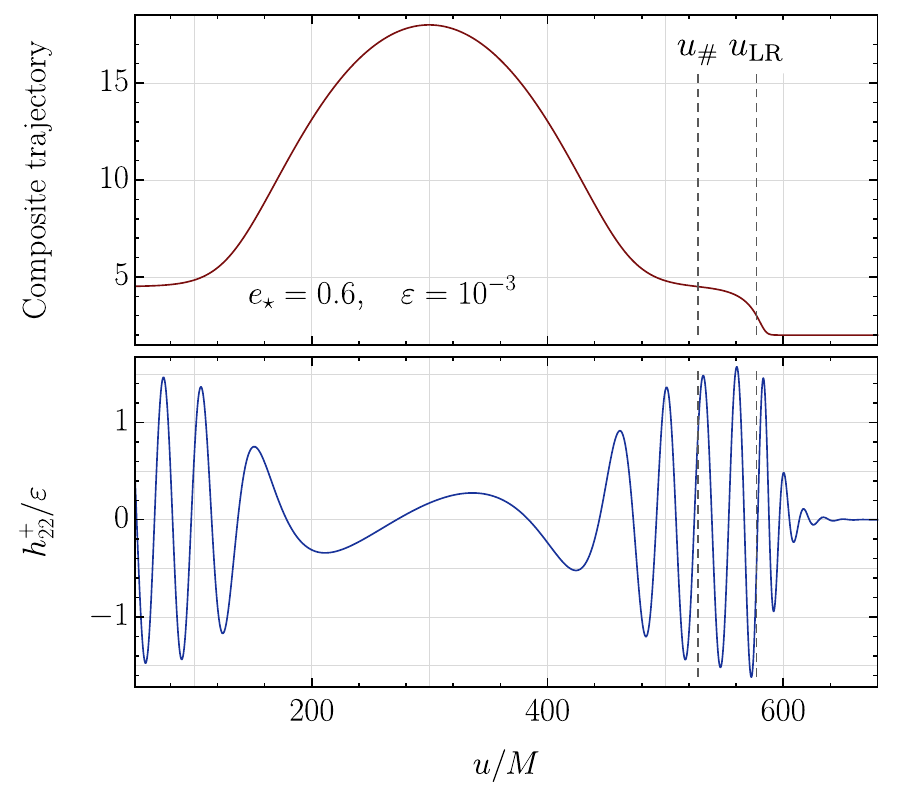}
        \label{fig:MR e06 1000 22 mode}
    \end{subfigure}
    \hfill
    \begin{subfigure}{0.49\textwidth}
        \centering
        \includegraphics[width=\linewidth]{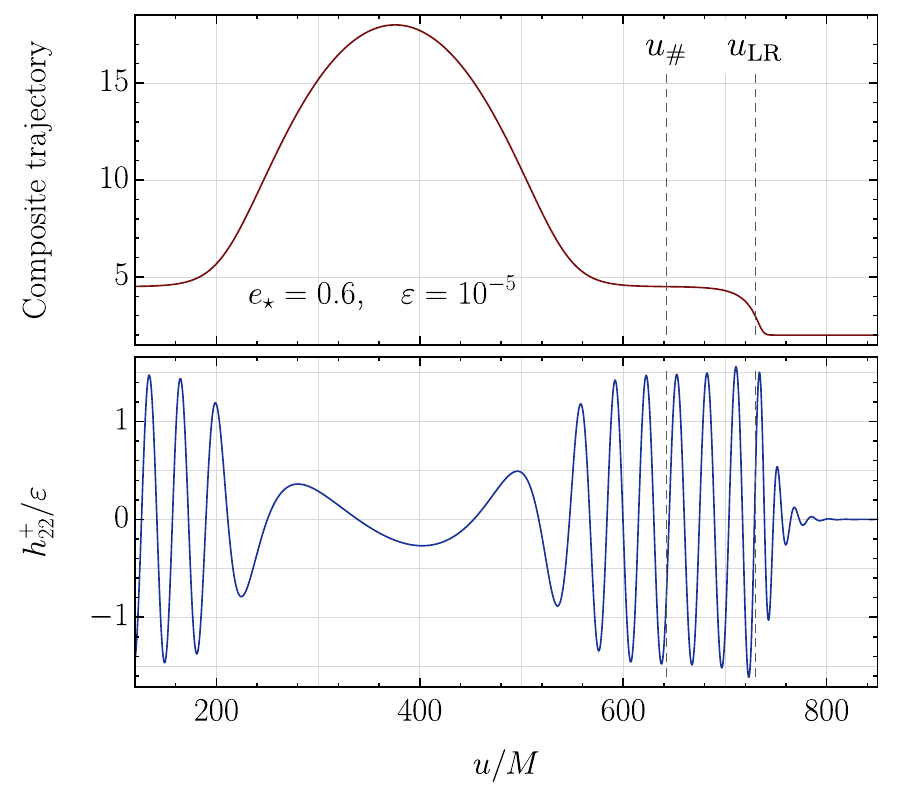}
        \label{fig:MR e06 100000 22 mode}
    \end{subfigure}

    \begin{subfigure}{0.49\textwidth}
    \centering
        \includegraphics[width=\linewidth]{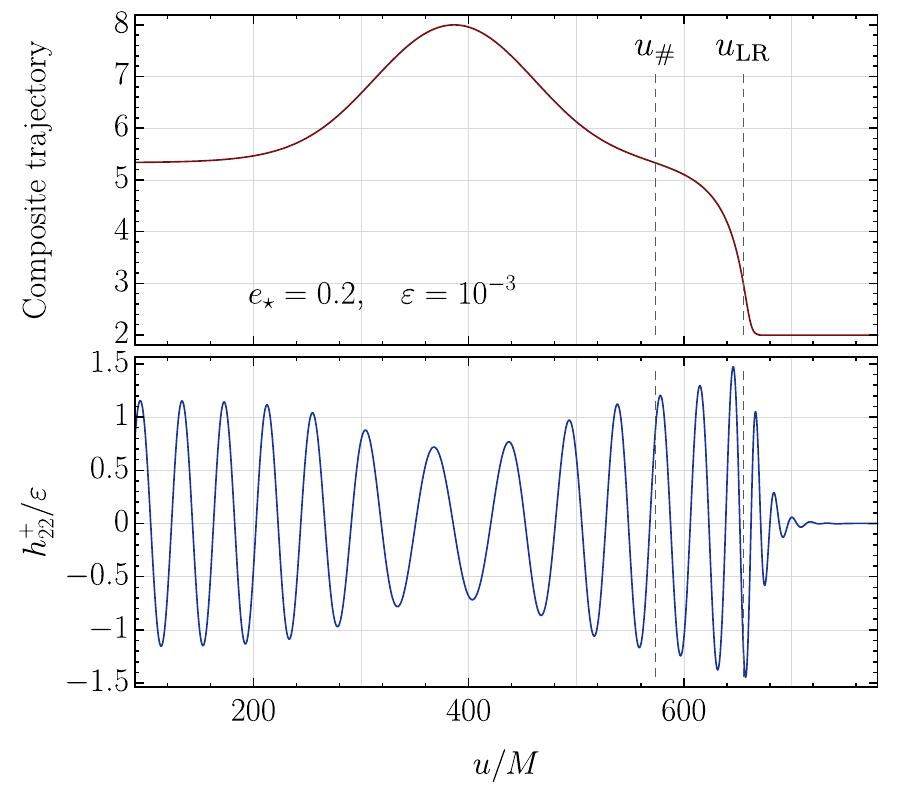}
        \label{fig:MR e02 1000 22 mode}
    \end{subfigure}
    \hfill
        \begin{subfigure}{0.49\textwidth}
    \centering
        \includegraphics[width=\linewidth]{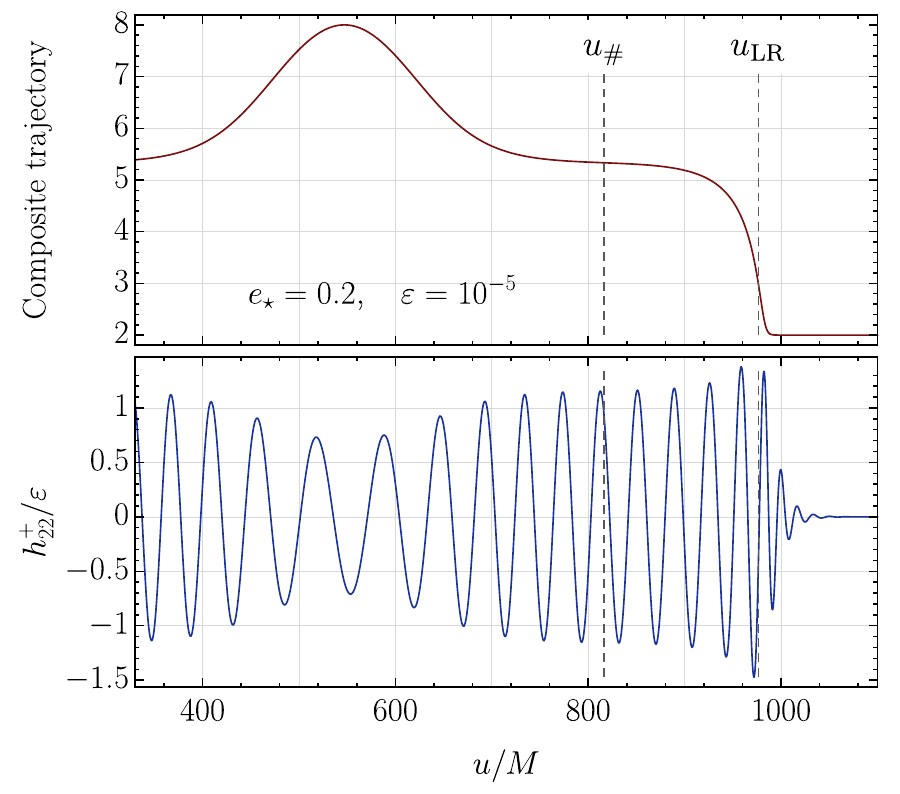}
        \label{fig:MR e02 100000 22 mode}
    \end{subfigure}
    \caption{\justifying Sample composite transition-plunge trajectories and associated gravitational waveforms. We show the waveform polarization $h^+_{\ell m}$ for the mode $(\ell,m)=(2,2)$ at null infinity for four combinations of mass ratio $\varepsilon$ and final eccentricity $e_\star$, as indicated. The time $u=0$ corresponds to separatrix crossing, which, in our setup, occurs immediately after the last periastron passage. Also indicated are the onset of plunge time $u_{\#}=t_p(\lambda_\#)-R$ and the retarded time $u_{\rm LR}$ at which the plunging particle crosses the black hole's light ring at $r=3M$. }
    \label{fig:merger-ringdown}
\end{figure*}
\end{center}

Figure~\ref{fig:merger-ringdown} shows a sample of transition trajectories with associated $h_{22}^{+}$ waveforms for a selection of $\varepsilon$ and $e_\star$ values. In these plots, once again, we associate events on the orbit with waveform instances at null infinity via the retardation rule $u=t_p(\lambda)-R$, with $u=0$ corresponding to separatrix crossing.  Recall that in our examples the separatrix is crossed very soon after the last periastron passage, and the orbit completes one full radial excursion to apoapsis and back before whirling and plunging. The final approach therefore accounts for most of the visible post-separatrix signal, while the transition and plunge are comparatively short.

\begin{figure}
    \centering
    \includegraphics[width=0.99\linewidth]{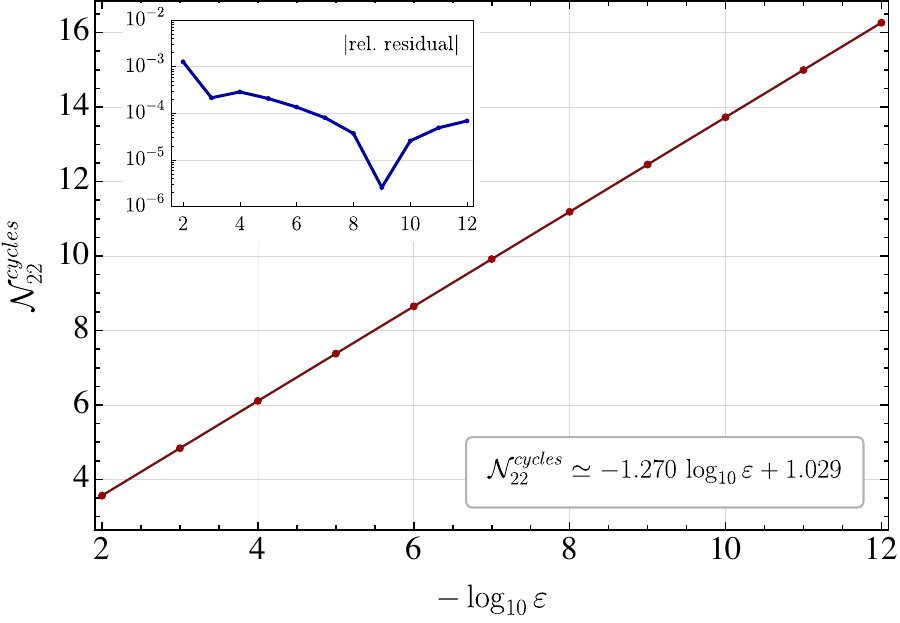}
    \caption{\justifying Number of cycles $\mathcal{N}$ in the $(2,2)$ waveform polarization mode between the last apastron and the light-ring crossing, as a function of mass ratio $\varepsilon$. 
    Each point corresponds to one transition-plunge trajectory computed with eccentricity $e_\star =0.6$ and crossing phase $\psi_{r\star} = \sqrt{\varepsilon}$.
    The logarithmic dependence of the transition time on the mass ratio is manifest.
    The solid line is the linear fit model shown in the bottom right, and the inset displays the 
    relative difference between the data points and the fit model. 
    }
    \label{fig:Ncycles_vs_logeps}
\end{figure}

As a final diagnostic, we look at the number of transition waveform cycles in the $(2,2)$ mode as a function of $\varepsilon$ at fixed $e_\star$. For each value of $\varepsilon$ we count cycles between the last apastron passage at $u_{\rm ap}:=t_p(\lambda_{\rm ap})-R$ and the crossing of the black hole's light ring by the particle. Our results are presented in Figure~\ref{fig:Ncycles_vs_logeps}, illustrating very clearly the expected logarithmic dependence between the number of cycles (as a proxy for the transition's duration) and the mass ratio.

\section{Concluding remarks and future work}
\label{sec:conclusion}

In this work we have begun a systematic formulation of the transition to plunge in eccentric binaries in the framework of self-force theory, presenting here a leading-order solution that describes the motion from the separatrix crossing until the eventual capture by the black hole. Our solution is a composite of two geodesic (homoclinic and heteroclinic) segments that approximate the final approach and plunge motions. The two are smoothly joined through a local transition solution using matched asymptotic expansions. The only self-force input needed for this composite solution is the excess energy parameter $\Delta_\#$, or equivalently the radial transition velocity $v_\#$, whose determination involves an integration of the local gravitational self-force along the geodesic of the final approach. This is also the only input piece that is not available analytically and must be obtained numerically. 

We have called special attention to the fact that the transition velocity $v_\#$, and hence also the composite solution itself, depend sensitively on the crossing phase $\psi_{r\star}$. We have explored this dependence in a scalar-charge toy model where full self-force information is available. Demonstrated most strikingly in Fig.~\ref{fig:lambdaH scalar}, the dependence of the transition dynamics on the crossing phase shows a critical behavior at $\psi_{r\star}=0$. This type of behavior has already been identified in previous work by others \cite{Becker:2024xdi,Becker:2025zzw,Faggioli:2025hff,Faggioli:2026alx} (``chifurcation'' in the language of Ref.~\cite{Becker:2024xdi}, where the radial anomaly was denoted by $\chi$; here, perhaps, ``psifurcation''). In the purely gravitational case we have numerically computed the velocity $v_\#$ (as a function of the transition eccentricity) in the special case where the separatrix is crossed right after the last periastron passage, a case where the relevant self-force information could be conveniently obtained from asymptotic fluxes. 

As mentioned, our transition model in its current form fails for $|\psi_{r\star}|\lesssim\sqrt{\varepsilon}$, i.e.~in the nongeneric case where the separatrix happens to be crossed very close to periastron. A symptom of the problem is that the time interval $\lambda_{\rm ap}$ in Eq.~\eqref{eq:lambda apoapsis} between the separatrix crossing and the apastron becomes divergent in the limit $\psi_{r\star}\to 0$ (or, equivalently, $r_p^\star\to r_\star$), when the homoclinic geodesic that makes up the final approach segment settles into an infinite whirl. Furthermore, in the specific case $\psi_{r\star}\to 0^-$ (i.e., when the separatrix is crossed immediately {\it before} periastron, followed by transition without an extra radial excursion) we have $\Delta_\#\to 0$ as well as $v_\#\to 0$, and our model fails to describe a transition. This failure occurs because at very small $|\psi_{r\star}|$ the homoclinic geodesic is extended too far into the transition regime, where it no longer serves as a good approximation. For instance, as mentioned, the geodesic velocity in Eq.~\eqref{vstar} acquires extra non-negligible terms due to the radiative drift of the effective potential, which must be taken into account. 

To address the limitation of our model in the nongeneric initial-data case $|\psi_{r\star}|\lesssim\sqrt{\varepsilon}$, one would need to consider three separate subcases, each demanding its own treatment. The first scenario is that of an extreme fine-tuning that keeps the particle close to the (outwardly evolving) unstable circular orbit for a period of time much greater than $|\log\varepsilon|$. This is the case studied in Ref.~\cite{Gundlach:2012aj}, where it was shown that with an exponential fine tuning of the initial conditions, the system can be made to evolve along the critical curve over a period of time $\propto \varepsilon^{-1}$, until the ISCO is reached ``from the inside''. The orbital trajectory under such extremely nongeneric conditions was obtained in Ref.~\cite{Gundlach:2012aj}, and could be used to inform a model of the very long transition in this case. However, the case is, of course, of little astrophysical relevance. 

In the other two scenarios, $\psi_{r\star}$ is only polynomially small in $\sqrt\varepsilon$ and the transition duration remains logarithmic in $\varepsilon$, though the detailed dynamics is modified with respect to the generic case. In the first of these scenarios, the particle transits to plunge immediately, without an extra radial excursion. In this case, one would need to construct a refined local transition solution that takes into account the conservative piece of the local self-force, as well as the radiative drift effect on the local potential; a new composite solution could then be constructed based on this refined transition description via matched expansions. In the second scenario, the particle escapes outwards to perform one additional radial cycle. Since $\Delta_\#$ is finite (nonzero) in this case, our local transition solution remains appropriate, but an additional local solution must then be constructed around the separatrix crossing near the last periastron, possibly matched to an additional (earlier) homoclinic segment. We intend to develop and implement these ideas in separate work. 

A far more important extension of our work will be its numerical application with generic values of the crossing phase $\psi_{r\star}$ in the gravitational case. This will require code for calculating the gravitational self-force along homoclinic geodesics, unavailable at the time of completing this work. We are aware of several efforts to develop suitable methods and code, partly motivated by our work here, and it is likely that this capability will become available in the near future. Once it is, we intend to revisit and complete the numerical implementation of our method in the gravitational case by calculating the energy excess and transition velocity as functions on the full 2-dimensional space of $e_\star$ and $\psi_{r\star}$. This would also enable us to test our assumption $\Delta_\#>0$ more generally and explore its dependence on the perturbative gauge. With this at hand, the code infrastructure already in place (to be described in detail in Paper II) could be used to produce transition trajectories and associated gravitational waveforms across the full parameter space of inspirals into a Schwarzschild black hole.  

We emphasize that our method is already formulated here for (equatorial orbits around) a spinning primary, and therefore it is immediately ready for implementation in Kerr spacetime, once suitable self-force code is available. Our method would need to be generalized for the more generic case of nonplanar motion (inclined orbits), but we expect the essential structure of the transition dynamics to remain unaltered and the general idea of composite solutions to carry over. (Note we have deliberately adopted the Mino time in our formulation, anticipating the extension to generic orbits where this choice ensures separability of the equations of motion; working with proper time would have otherwise been simpler in the restricted case of equatorial motion considered here.) A further relevant extension would add spin to the secondary too. Finally, it would be interesting to understand the transition to ISCO-type transition behavior at small values of the eccentricity $e_\star$. 

Our leading-order transition model is uniformly accurate in the sense that deviations from the true behavior should scale as $\varepsilon$ (or as $\varepsilon\log\varepsilon$ at worst) for $\varepsilon\ll 1$ anywhere between the separatrix crossing and the eventual capture by the black hole. However, there remains an important question of gauge dependence: Our very definition of separatrix crossing depends on the perturbative gauge, and so do, in general, the values of the energy excess and transition velocity. The resolution of this gauge ambiguity would likely require an extension of our treatment to the next order in perturbation theory, as well as its incorporation in a complete inspiral-transition model. Higher-order extensions may also enable pushing the validity of the transition model toward the comparable-mass binary domain, as demonstrated in the case of circularized systems \cite{Honet:2025dho}.

Our ultimate goal is to incorporate our transition model as a component of the waveform-generating code platform FastEMRIWaveforms (\textsc{few}) \cite{Katz:2021yft,Speri:2023jte,Chapman-Bird:2025xtd}, and this has directed some of our design choices. Most crucially, our method adopts \textsc{few}'s offline/online architecture, whereby a database of computationally expensive input is produced and stored in advance, so that on-the-fly waveform generation for search and inference of real data becomes extremely fast. In our method, specifically, one can produce an extensive database of $\Delta_\#$ values, which require expensive self-force calculations, ahead of time. This is then used for extremely fast online production of transition and plunge waveforms.   

\section*{Acknowledgments}

G.C. and G.L. gratefully thank 
Andrea Campoleoni, Guglielmo Faggioli and Devin R. Becker  for useful discussions.
L.B. wishes to thank Maarten van de Meent for insightful conversations. 
L.B. further acknowledges support from the STFC via Grants No.~UKRI/ST/B001170/1 and UKRI/ST/B000965/1.
This publication has emanated from research conducted with the financial support of Taighde Éireann – Research Ireland under Grant number GOIPD/2026/2992.
The research also received funding from the European Union via ERC grant GWSky/101167314. Views and opinions expressed are however those of the author(s) only and do not necessarily reflect those of the European Union or the European Research Council Executive Agency. Neither the European Union nor the granting authority can be held responsible for them. G.C. is Research Director of the FNRS. The work of G.L. was supported by the Fonds de la Recherche Scientifique (F.R.S.-FNRS) under Grant No.~T.0047.24. G.A.P. acknowledge the support of the Win4Project grant ETLOG of the Walloon Region for the Einstein Telescope.
Computations were performed on the HPC system Viper at the Max Planck Computing and Data Facility.
Computational resources have also been provided by the Consortium des Équipements de Calcul Intensif (CÉCI), funded by the Fonds de la Recherche Scientifique de Belgique (F.R.S.-FNRS) under Grant No.~2.5020.11 and by the Walloon Region.
The authors acknowledge the use of ChatGPT Astra to help suggest and prose some arguments, draw diagrams and check computations and codes; and Claude Fable, Opus, and Sonnet for the development of the homoclinic scalar self-force code, assistance with generating the plots, and proofreading of the manuscript. All arguments and text were written and verified by the authors.
This work makes use of the Black Hole Perturbation Toolkit \cite{BHPToolkit}.

\appendix

\bibliography{refs}

\end{document}